\documentclass[prl, aps, nofootinbib, twocolumn, amssymb, superscriptaddress, 10pt]{revtex4-2}
\usepackage{amsmath}
\usepackage{amssymb}
\usepackage{amsthm}
\usepackage{amsfonts}
\usepackage{enumerate}
\usepackage{latexsym}
\usepackage{color}
\usepackage{xcolor}
\usepackage{setspace}
\usepackage{blindtext}
\usepackage{dsfont}
\usepackage{tikz}
\usepackage{mathrsfs}
\usepackage{mathtools}

\usepackage[normalem]{ulem}
\allowdisplaybreaks

\usepackage{lipsum}

\usepackage{stackengine}
\usepackage{bbold}

\usepackage{bm}
\usepackage{graphicx}

\usepackage{hyperref}
\hypersetup{
pdfnewwindow=true, colorlinks=true,
linkcolor=red, anchorcolor=red,
citecolor=red, filecolor=red,
menucolor=red, urlcolor=red}

\usepackage{pifont}% http://ctan.org/pkg/pifont

\usepackage{mathdots}

\newcommand{\beginsupplement}{
        \setcounter{table}{0}
        \renewcommand{\thetable}{S\arabic{table}}
        \setcounter{figure}{0}
        \renewcommand{\thefigure}{S\arabic{figure}}
        \setcounter{equation}{0}
        \renewcommand{\theequation}{S\arabic{equation}}
        \setcounter{section}{0}
        \renewcommand{\thesection}{\Alph{section}}
        \setcounter{subsection}{0}
        \renewcommand{\thesubsection}{\arabic{subsection}}
        \setcounter{subsubsection}{0}
        \renewcommand{\thesubsubsection}{\alph{subsubsection}}
}

\newcommand{\vk}{{\mathbf{k}}}

\newcommand{\vq}{{\mathbf{q}}}
\newcommand{\vcr}{{\mathbf{R}}}
\newcommand{\vlr}{{\mathbf{r}}}

\begin{document}

\title{Continuous Symmetry Breaking and Multi-partite Entanglement Witness}

\author{Fang Xie}
\email{fx7@rice.edu}
\affiliation{Department of Physics \& Astronomy,  Extreme Quantum Materials Alliance, Smalley Curl Institute, Rice University, Houston, Texas 77005, USA}
\affiliation{Rice Academy of Fellow, Rice University, Houston, Texas 77005, USA}

\author{Yuan Fang}
\affiliation{Department of Physics \& Astronomy,  Extreme Quantum Materials Alliance, Smalley Curl Institute, Rice University, Houston, Texas 77005, USA}

\author{Michael Arshawsky}
\affiliation{Department of Physics \& Astronomy,  Extreme Quantum Materials Alliance, Smalley Curl Institute, Rice University, Houston, Texas 77005, USA}

\author{Nicolas Pardave}
\affiliation{Department of Physics, Applied Physics, and Astronomy, Rensselaer Polytechnic Institute, Troy, New York 12180, USA}

\author{Xiangyi Meng}
\affiliation{Department of Physics, Applied Physics, and Astronomy, Rensselaer Polytechnic Institute, Troy, New York 12180, USA}

\author{Cameron Cogburn}
\affiliation{Future of Computing Institute, Rensselaer Polytechnic Institute, Troy, New York 12180, USA}

\author{Qimiao Si}
\email{qmsi@rice.edu}
\affiliation{Department of Physics \& Astronomy,  Extreme Quantum Materials Alliance, Smalley Curl Institute, Rice University, Houston, Texas 77005, USA}

\date{\today}

\begin{abstract}
    Quantum Fisher information (QFI) has emerged as a key quantum information tool to characterize multi-partite entanglement in condensed matter systems.
    In this work, we investigate the properties of QFI in ground states with spontaneously broken continuous symmetries.
    We derive a rigorous lower bound of the QFI, relating it directly to the dispersion of Goldstone modes.
    We show how this nonperturbative bound guides numerical calculations on finite-size clusters.
    This is done using two exemplary antiferromagnetic Heisenberg models, respectively defined on the square lattice and a one-dimentional comb lattice.
    Our results demonstrate a systematic way of finding local observables that maximize the normalized QFI. 
    We also study a cluster Kondo model and show how the competing interactions of the spins to fermionic degrees of freedom affect the QFI.
    General implications of our results for systems with more complex collective excitations are discussed.
    Our findings are expected to motivate spectroscopic experiments on entanglement witnesses in different types of ordered quantum materials, elucidate the nature of low-energy excitations in realistic systems such as heavy fermion metals, and guide future studies of quantum Fisher information on quantum processors.
\end{abstract}

\maketitle

{\it \color{blue} Introduction}---
Quantum information science is built upon fundamental concepts such as entanglement, which arises in quantum systems with multiple degrees of freedom \cite{Amico2008Entanglement, Nielsen_Chuang_2010}.
Theoretical tools from quantum information science not only enables quantum computation that promises to outperform any classical hardware \cite{Chitambar2019Quantum}, but also contribute to our understanding of the physics of quantum many-body systems.
For example, abundant theoretical progress has been made in understanding entanglement entropy in quantum many-body systems \cite{Kitaev2006Topological, Li2008Entanglement, Wolf2008AreaLaw}, though its application is rather limited by the difficulty in experimental accessibility.
Entanglement can also be quantified through correlations that surpass classical bounds, a canonical example being the violation of Bell's inequality \cite{Bell1964Einstein} in two-qubit systems.

The quantum Fisher information (QFI), defined in terms of 
appropriately chosen local operators, plays a similar role in quantum many-body states \cite{Hyllus2012Fisher, Toth2012Multipartite, Hauke2016Measuring, Pezze2018QuantumMetrology, Liu2019Quantum}.
Upon normalization by the system size and the norm of the chosen local operator, the normalized QFI density (nQFI) provides a lower bound on the multi-partite {\it entanglement depth}, which quantifies how many ``qubits'' in the system are entangled with each other \cite{Hyllus2012Fisher, Toth2012Multipartite}.
This makes nQFI a useful {\it entanglement witness}, with the additional advantage that it is experimentally accessible \cite{Hauke2016Measuring}.
In the case of a pure state, QFI is the variance of the chosen local operator; as such, it also is connected with concepts such as quantum geometry \cite{Souza2000Polarization}.
Its potential for elucidating outstanding questions of many-body physics has been illustrated by recent studies about strange metals of antiferromagnetically-correlated heavy fermion systems. 
Spin QFI certifies spin entanglement of the resonating-valence-bond type, thereby disrupting the formation of heavy quasiparticles \cite{Fang2025Amplified}, a result that is supported by existing \cite{Fang2025Amplified} and new \cite{Mazza2026Quantum} experimental results from spectroscopic measurements. 
It has been recognized that spontaneous symmetry breaking (SSB) in the form of antiferromagnetic order enables new operators -- the transverse component of the staggered magnetization -- that witness spin-spin entanglement \cite{Fang2026Quantum, Simeth2026Quantum}, implicating the breakdown of heavy quasiparticles. This raises the intriguing question about the type of SSB that may yield a large nQFI.

In this work, we show that the nQFI in a ground state with a spontaneously broken continuous symmetry is rigorously bounded in a specific way by the energy dispersion of the Goldstone modes. 
We have done so by constructing a bound on the momentum-dependent correlation functions based on the celebrated Goldstone's theorem \cite{Goldstone1961Field, Goldstone1962Broken, Wagner1966Long, Landau1981Energy, Stringari1994Spin, Watanabe2024Critical}. 
Our result provides a systematic way of identifying the optimal local operator to maximize the nQFI in SSB states.
In addition to their experimental implications, our results also offer a rarefied guide for finite-size numerical studies of the QFI in quantum many-body systems, providing a benchmark for verifying and interpreting the finite-size behavior of the numerical results.

{\it \color{blue} QFI as an entanglement witness}---
The QFI of a probe operator $\hat{O}_{\mathbf{q}} = \sum_{\mathbf{R}} \hat{O}_{\mathbf{R}} e^{i\mathbf{q}\cdot\vcr}$ (with local Hermitian operators $\hat{O}_\vcr$ acting within unit cell $\vcr$) for a pure state $|\varphi \rangle$ is given as follows:
\begin{equation}\label{eqn:qfi-pure-state}
   F_Q\left(\varphi, \hat{O}_\vq\right) = 4 \left(\langle \varphi | \hat{O}_{-\vq} \hat{O}_{\vq} | \varphi \rangle - \left| \langle \varphi| \hat{O}_\vq |\varphi \rangle\right|^2\right)\,.
\end{equation}
When $\varphi$ is expressed as a product state of entangled subsystems, the multipartite entanglement depth $m$ is defined as the size of the largest subsystem that is entangled within itself but disentangled from the rest of the system. 
As an entanglement witness \cite{Hyllus2012Fisher, Toth2012Multipartite}, the normalized QFI lower-bounds the multipartite entanglement depth $m$:
\begin{equation}
    {\rm nQFI} \equiv \frac{F_Q}{N_C (h_{\rm max} - h_{\rm min})^2} \leq m\,,
\end{equation}
where $h_{\min}$ and $h_{\max}$ are the minimum and maximum eigenvalues of $\hat{O}_{\mathbf{R}}$, respectively. 
Further details about the QFI are provided in the {\it End Matter} and in the Supplemental Material (SM) \cite{supplemental_material}.
It has been the subject of extensive theoretical research across both qubit and fermion systems \cite{Hauke2016Measuring, Zhang2022Multipartite,Menon2023Multipartite, Abboud2026LeggettGarg, Zhou2026Quantum, Simeth2026Quantum, Fang2026Quantum, Malla2024Detecting, Bippus2025Entanglement, Liu2025Entanglement, Fang2025Amplified,  Wang2025Local, Chowdhury2026Information, Fang2026Quantum, Wuttig2026Probing}, while experimental efforts have successfully probed and quantified it across various physical platforms \cite{Laurell2025Witnessing, Scheie2024Proximate, Ren2024Witnessing, TenHuisen-PRX26, Balut2025QuantumFisher, Fang2025Amplified,Mazza2026Quantum, Yan2026ManyBody}.
Identifying an optimal operator that can capture the potentially extensive multi-partite entanglement of a quantum many-body state in macroscopic quantum materials is a nontrivial task.

{\it \color{blue} QFI lower bound in symmetry breaking phases}---
We focus on the phases with spontaneous breaking of {\it continuous} symmetries at {\it zero temperature}.
In SSB states, the order parameter can be expressed as the ground state expectation value of the commutator between the broken symmetry generator and some local operator $\hat{X}$.
For example, in the Kondo-destroyed ordered phase of the antiferromagnetic Kondo lattice system discussed above, $\hat{X}$ corresponds to the spin component transverse to the order parameter. 
SSB itself may bound correlation functions \cite{Dyson1978Phase, Shastry1992Bounds}.
Here, we derive a general lower bound on the nQFI of this $\hat{X}$ operator by the Goldstone-mode dispersion.

Given a Hermitian operator $\hat{Q} = \sum_\vcr \hat{\rho}_\vcr$ that commutes with the Hamiltonian $\hat{H}$, we define $\hat{Q}$ as the charge of a continuous symmetry, with the local operators $\hat{\rho}_\vcr$ representing its corresponding charge density.
SSB is therefore defined by the presence of a state $\Psi_G$ in the {\it degenerate ground state} manifold, which is {\it not} an eigenstate of a symmetry generator $\hat{Q}$.

{\it Goldstone's theorem} establishes the existence of gapless excitations whenever the ground state exhibits SSB of a continuous symmetry.
To recall the proof, a nonvanishing {\it order parameter} can be formally defined as $\lambda_\vq = -i \langle \Psi_G| [\hat{\rho}_\vq, \hat{X}_{-\vq}] |\Psi_G\rangle/N_C$, where $N_C$ is the total number of unit cells in the system, which (along with the Fourier transforms below) is defined with respect to the unit cell of the ordered state. 
Here, $\hat{\rho}_{\vq}$ and $\hat{X}_{-\vq}$ are the Fourier transforms of the charge density operator $\hat{\rho}_{\mathbf{R}}$ and some local Hermitian operator $\hat{X}_{\vcr}$, respectively.
For example, in a ferromagnetic Heisenberg spin system, the order parameter $\lambda$ can be chosen as the expectation value of the spin component along the direction of magnetization, while $\hat{\rho}_{\vcr}$ and $\hat{X}_{\vcr}$ can be identified with the two transverse spin components.
Since $\hat{\rho}_{\vq = \mathbf{0}} = \hat{Q}$, a nonzero order parameter ($\lambda_\mathbf{0} \neq 0$) implies that $\Psi_G$ is not an eigenstate of $\hat{Q}$, and therefore exhibits SSB.

Given the definition of the ground state order parameter in terms of the expectation value of a commutator, {\it Bogoliubov's inequality} \cite{bogolivbov1970lectures} can be applied to connect $\lambda_\vq$ with the correlation functions of $\hat{\rho}$ and $\hat{X}$ operators, and the energy of certain excited states.
Specifically, the definition of $\lambda_{\vq}$ contains the contribution from operator $\hat{\rho}_{\vq}$ applied to $\Psi_G$, which projects into excited states with total momentum $\pm \mathbf{q}$.
As is standard, combining Bogoliubov's inequality with {\it Feynman-Bijl bound} \cite{Bijl1940Lowest,Feynman1954Atomic, Feynman1956Energy} establishes the existence of gapless excitations (Sec.~\ref{appsec:goldstone-proof} of the SM, Ref.~\cite{supplemental_material}).

We then reach the crux of the matter for this work. 
For a given dispersion of the Goldstone modes, Bogoliubov's inequality
constrains the correlation functions of $\hat{X}$.
Noticing that the nQFI defined in Eq.~(\ref{eqn:qfi-pure-state}) is also a correlation function of a chosen operator, we establish a lower bound on the nQFI of $\hat{X}$.
In particular, for a small nonzero momentum $\vq$, the nQFI for the Fourier transform $\hat{X}_\vq$ obeys the lower bound:
\begin{equation}\label{eqn:qfi-inequality}
    {\rm nQFI}\left(\Psi_G, \hat{X}_\vq\right) \geq \mathcal{K}\cdot\frac{\Delta(\vq)|\lambda_\vq|^2}{q^2}\,.
\end{equation}
Here $\Delta(\vq)$ is the {\it lowest excitation energy with momentum $\pm\vq$}, and $\mathcal{K}$ is a constant coefficient {\it independent} of the system size.
Importantly, evaluating this constant does not require knowledge of the exact ground state, making the bound accessible without solving the underlying many-body problem. 
Its precise form is derived in Sec.~\ref{appsec:ssb-qfi} of the SM \cite{supplemental_material}.

\begin{figure}[t]
    \centering
    \includegraphics[width=\linewidth]{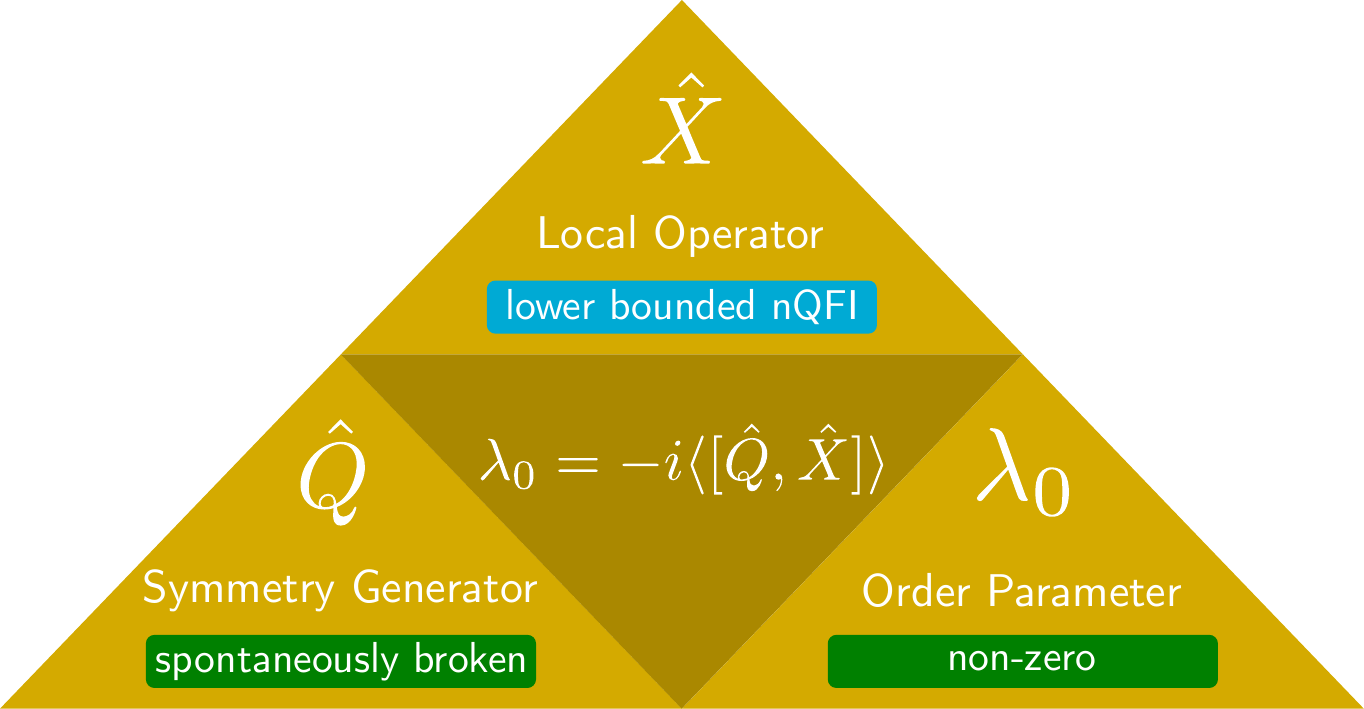}
    \caption{The relationship among the three central objects, i.e., the symmetry generator $\hat{Q}$, the order parameter $\lambda_\mathbf{0}$, and the local probing operator $\hat{X}$.
    }
    \label{fig:intro}
\end{figure}

We emphasize that three major objects are involved in this lower bound: (i) the generator of the broken symmetry $\hat{Q}$, (ii) the order parameter which quantifies the symmetry breaking $\lambda_\mathbf{0}$, and (iii) the local probing operator $\hat{X}$, whose commutator with $\hat{Q}$ gives the order parameter.
With these objects identified, if a ground state $\Psi_G$ breaks the symmetry associated with $\hat{Q}$, i.e., $\lambda_\mathbf{0}\neq 0$, inequality (\ref{eqn:qfi-inequality}) gives us a {\it lower} bound for the nQFI associated with local probing operator $\hat{X}$.
Their relationship is summarized in Fig.~\ref{fig:intro}.

{\it \color{blue} Finite-size scaling of the nQFI}---
For the ground state, QFI is a variance or, equivalently, an equal-time correlator. Accordingly, it is a convenient quantity to calculate on finite-size clusters of lattice models for many-body systems.
We envision doing so using quantum processors in the future. 
To set the stage, here we report the result of classical calculations. 
We demonstrate here that the aforementioned bound on the QFI 
provides an important guidance in analyzing the finite-size scaling behavior of the nQFI.

Inside a SSB phase, if there are no lower energy excitations than the Goldstone modes with dispersion $\Delta(\vq) \propto q^\alpha$, the nQFI of $\hat{X}_{\pm\vq}$ operators will be lower bounded by a quantity proportional to $\lambda_\mathbf{0}^2 q^{\alpha-2}$.
For a finite size system with linear dimension $L$, the smallest nonzero wave vector scales as $|\vq_{\rm min}| \sim \frac{2\pi}{L} \sim N_{\rm tot}^{-1/d}$, where $d$ denotes the spatial dimension.
Consequently, the lower bound of nQFI evaluated at $\vq_{\rm min}$ scales with system size as $N_{\rm tot}^\beta$ with $\beta = \frac{2-\alpha}{d}$.
Even though, for $N=\infty$ and $\vq = \mathbf{0}$, the inequality (\ref{eqn:qfi-inequality}) is no longer valid, we expect the system size scaling law at $\vq = \mathbf{0}$ to be ${\rm nQFI}(\Psi_G, \hat{X}_{\vq=\mathbf{0}}) \sim N_{\rm tot}^{\beta}$.

This indicates that, in the thermodynamic limit, the nQFI {\it may saturate} to finite values for SSB states with quadratic ($\alpha=2$) Goldstone modes, whereas it {\it must diverge} to infinity for states with linear ($\alpha=1$) Goldstone modes.
In the following, we will demonstrate this relationship between the collective mode dispersion and nQFI using two concrete examples.

\begin{figure}[t]
    \centering
    \includegraphics[width=\linewidth]{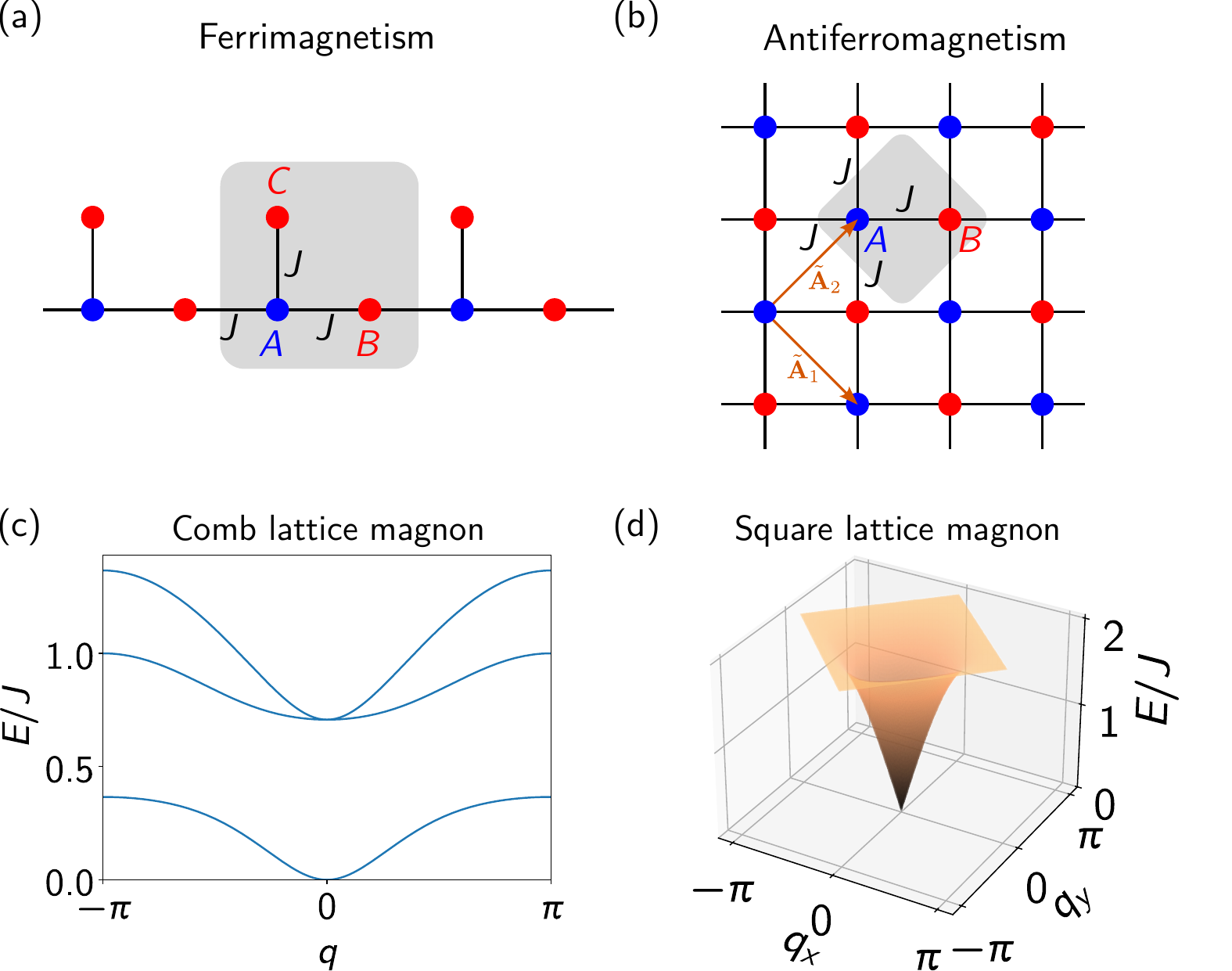}
    \caption{
    Sketches of the (a) comb lattice and (b) square lattice.
    The chosen unit cells are represented by gray boxes in both cases.
    Note that in panel (b), we use the doubled unit cell convention for the square lattice, and its basis vectors $\tilde{\mathbf{A}}_1$ and $\tilde{\mathbf{A}}_2$ are represented by the brown arrows.
    Magnon dispersions calculated by linear spin wave approximation for (c) the comb lattice model and (d) the square lattice model are also shown. 
    In panel (d) the spectrum is two-fold degenerate at every $\vq$.
    }
    \label{fig:models}
\end{figure}

{\it \color{blue} Application to bipartite Heisenberg models---}
Here, we present Heisenberg models on bipartite lattices to demonstrate the relationship between the Goldstone mode dispersion and the finite-size scaling of the nQFI.
The two Heisenberg models we consider here are sketched in Fig.~\ref{fig:models}, corresponding to a one dimensional model defined on {\it comb lattice} [Fig.~\ref{fig:models}(a)] and a two dimensional model defined on the {\it square lattice} [Fig.~\ref{fig:models}(b)], respectively. 
The two partitions of the lattice sites are represented by blue and red orbs in the sketches, and there only exist antiferromagnetic couplings between sites from different partitions. 
Hence, the Marshall-Lieb-Mattis (MLM) theorem \cite{marshall1955antiferromagnetism, Lieb1962Ordering} is applicable.
In particular, due to the unequal amount of sites on the red and blue sites, the ordered ground state of the comb lattice model has a nonvanishing total magnetic moment; 
in other words, it is a {\it ferrimagnetically} ordered state \cite{Wang2026Spontaneous}.
By contrast, the ground state of the square lattice model has a N\'eel order \cite{Manousakis1991Thespin, Chadha2026Establishing}.
Here we note that we have adopted the two-site unit cell convention labeled in Fig.~\ref{fig:models}(b) to account for the N\'eel order on the square lattice.

Based on nonlinear $\sigma$ model analysis, we expect the Goldstone modes in the ferrimagnetically and antiferromagnetically ordered states to have quadratic and linear dispersions, respectively \cite{auerbach2012interacting}.
Using the linear spin wave theory \cite{Holstein1940Field, ripka1986quantum}, we calculate the magnon dispersions for both models (see Sec.~\ref{appsec:linear-spin-wave} of the SM \cite{supplemental_material} for details). 
We found the modes disperse quadratically in the comb lattice model and linearly in the square lattice model, as shown in Figs.~\ref{fig:models}(c-d), respectively.
Since both types of Goldstone modes can be realized in these bipartite Heisenberg models, they are indeed the suitable platforms for studying the nQFI scaling behavior in ordered phases.
Without loss of generality, we choose the magnetic moments along $z$-axis.
In such case, $\hat{S}^{z}_{\rm tot}$ is the {\it unbroken} symmetry generator, while symmetries generated by $\hat{S}^{x}_{\rm tot}$ and $\hat{S}^{y}_{\rm tot}$ are spontaneously broken.
For notation convenience, we define the following local operators:
\begin{equation}
    \hat{O}_{\tilde{\vcr}, \mu} = \sum_{\alpha \in {\rm red}} \hat{S}^\mu_{\tilde{\vcr}, \alpha} - \sum_{\alpha \in {\rm blue}} \hat{S}^\mu_{\tilde{\vcr}, \alpha}\,,
\end{equation}
where $\tilde{\vcr}$ stands for Bravais lattice vectors, $\alpha$ 
marks the sublattice within each unit cell, and  $\mu = x, y, z$.
We can then pick the three key objects outlined in Fig.~\ref{fig:intro} as $\hat{Q} = \hat{S}_{\rm tot}^y$, $\hat{X} = \hat{O}_{x}$ and $\lambda_\mathbf{0} = \langle \Psi_G|\hat{O}_{z}| \Psi_G \rangle$.
In the following, we will analyze the scaling behaviors of nQFI in these two models.

\begin{figure}[t]
    \centering
    \includegraphics[width=\linewidth]{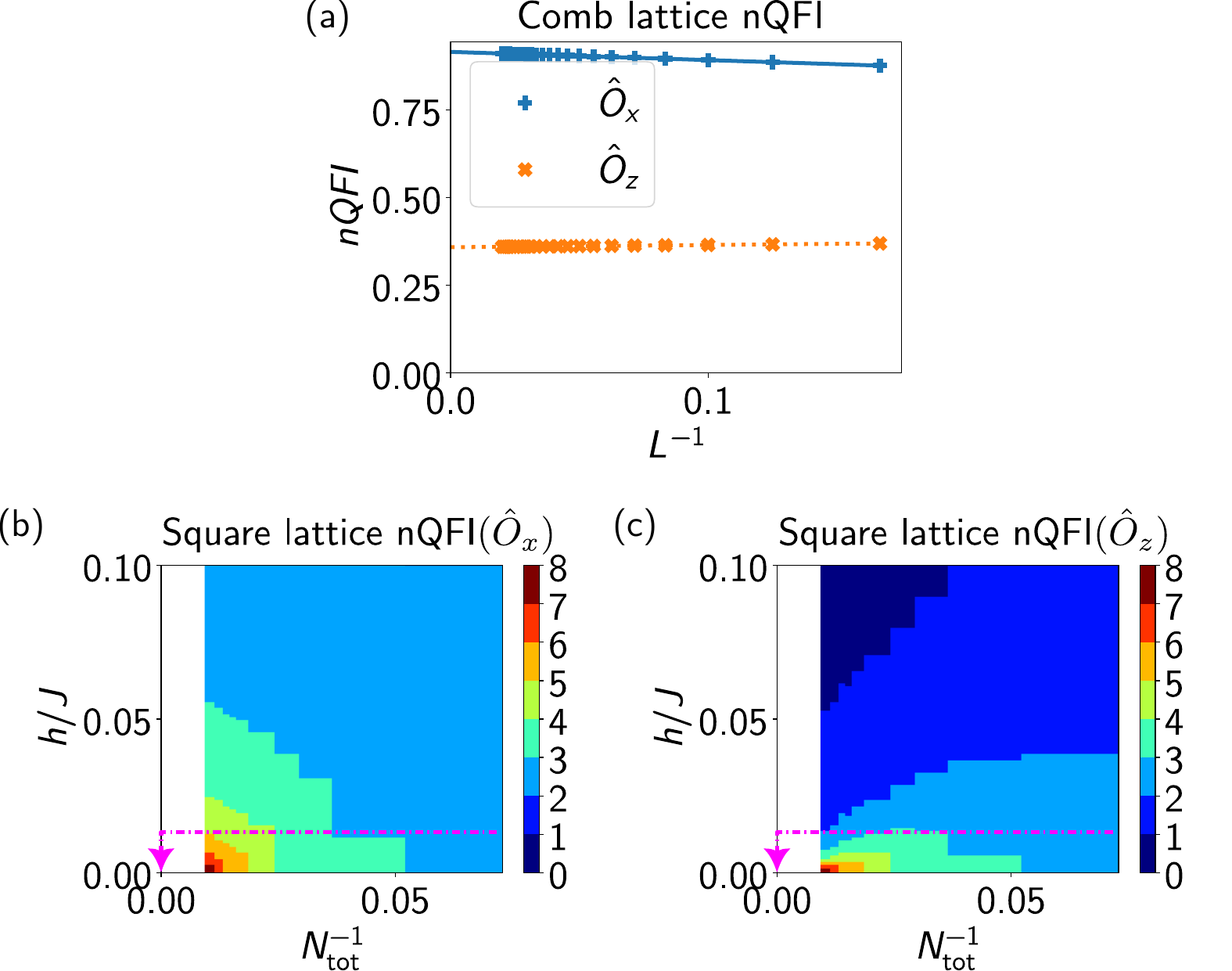}
    \caption{
    (a) Finite size scaling analysis of the normalized QFI of both $\hat{O}_z$ and $\hat{O}_x$ operators solved by DMRG.
    Both values converge in the thermodynamic limit.
    (b-c) The nQFI of the $\hat{O}_x$ and $\hat{O}_z$ operators for the square lattice model with varying training field strength on different system sizes solved by DMRG. 
    Open boundary condition is used in the simulation of both models.
    }
    \label{fig:dmrg}
\end{figure}

We first analyze the results of the comb lattice model.
Similar to the ferromagnetic order, a ferrimagnetic state with quadratic Goldstone modes can still happen at $T = 0$ even in one dimension without violating the Hohenberg-Mermin-Wagner theorem \cite{Hohenberg1967Existence, Mermin1966Absence, Watanabe2024Critical, Wang2026Spontaneous}.
The key distinction is that the ferromagnetic state is a simple product state, whereas the ferrimagnetic state is highly entangled.
Nonetheless, as argued in the previous section, a quadratic magnon dispersion leads to a finite nQFI lower bound, which does not grow with the system size.
We employ density matrix renormalization group (DMRG) simulation using \verb|ITensors.jl| \cite{itensor2022} to study the behavior of the nQFI in this system.
As per MLM theorem, for a comb lattice with $L$ unit cells, the ground state manifold is an $SU(2)$ multiplet with $S_{\rm tot} = \frac12 |N_{\rm red} - N_{\rm blue}| = L/2$, and its degeneracy is $2 S_{\rm tot} + 1 = L+1$.
To lift this ground state degeneracy and trigger an SSB ground state, we add a training field term $\hat{H}' = -h\sum_{\tilde{\vcr}} \hat{O}_{\tilde{\vcr}, z}$ into the Hamiltonian.
With an infinitesimal training field, the ground state degeneracy is lifted and the SSB state can be generated even for a finite-size system.
In the DMRG simulation, we choose $h/J = 0.01$, and evaluated the ground state nQFI of both $\hat{O}_x$ and $\hat{O}_z$ operators at $q = 0$ for different system sizes up to $L = 50$.
As shown in Fig.~\ref{fig:dmrg}(a), the nQFI saturate to finite values in the thermodynamic limit, in agreement with the predicted behavior of SSB states with quadratic Goldstone modes.

We then analyze the results of the square lattice model.
Since the numbers of red and blue sites are the same, the MLM theorem guarantees the ground state to be a nondegenerate singlet for any finite-size systems.
This unfortunately means that an infinitesimal training field {\it cannot} trigger an SSB ground state for finite-size systems.
Instead, SSB can only be achieved when the thermodynamic limit is taken before taking the zero training field limit \cite{Kaplan1989Order, Tasaki2019Long}.
To proceed, we perform the DMRG simulation on lattices up to $12\times 8 = 96$ sites with {\it varying} training fields.
Fig.~\ref{fig:dmrg}(b) presents the nQFI of $\hat{O}_x$ as a function of the training field and system size. 
One notice that the nQFI increases with {\it increasing} system size and {\it decreasing} training field.
As explained, along the purple dashed line (taking the thermodynamic limit first and the zero-field limit second), we approach the SSB ground state. 
Along this path, the nQFI continues to grow with system size.
Indeed, this is a supporting evidence of our nQFI lower bound in SSB states with linear Goldstone modes, and is also in agreement with the
results of Refs.~\cite{Fang2026Quantum, Simeth2026Quantum} obtained from linear spin wave theory.
In Fig.~\ref{fig:dmrg}(c), we also present the nQFI of $\hat{O}_z$ operator.
We note that, it {\it decreases} with {\it increasing} system size when $h \neq 0$, which behaves very differently from that of $\hat{O}_x$ operator.

Further details of the numerical calculation can be found in Sec.~\ref{appsec:ed-dmrg} of the SM \cite{supplemental_material}, where we also discuss the scaling fitting of nQFI in the square lattice model, the bond dimension analysis of the DMRG calculation, as well as the results based on an exact diagonalization of these models.

{\it \color{blue} Towards the destruction of an ordered state with a Kondo cluster model}---
So far we have assumed that the Goldstone modes are truly the lowest excitation at a nonzero wave vector $\vq$.
In broader interacting systems, the Goldstone modes can have decay channels, which may consequently lead to a {\it suppression} of nQFI.
A typical example is a Kondo lattice, where magnetic excitations interact with gapless conduction electrons.
Moreover, sufficiently strong Kondo interactions can even destabilize the SSB state itself, providing a setting for a finite-size study of the nQFI through such a process.

\begin{figure}[t]
    \centering
    \includegraphics[width=\linewidth]{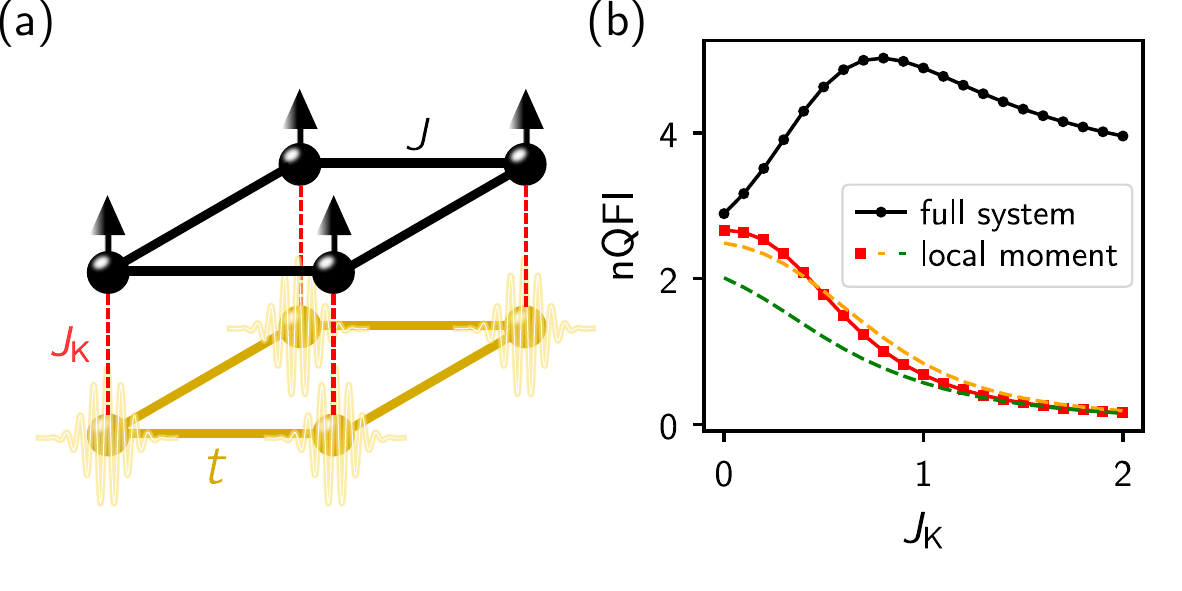}
    \caption{
    (a) The sketch of a four-site Kondo cluster.
    (b) nQFI as a function of $J_{\mathrm K}$ at zero training field for the full system (local moments and electrons) with staggered spin operator $\sum_i(-)^i(\hat S_i^z-\hat n_{i\uparrow}+\hat n_{i\downarrow})$ (black) and restricted to the local-moment subsystem with $\sum_i(-)^i\hat S_i^z$ (red). 
    Orange and green dashed lines show the local-moment subsystem nQFI for $\sum_i(-)^i\hat S_i^x$ and $\sum_i(-)^i\hat S_i^z$, respectively, at a nonzero training field ($h/J=0.2$) that simulates SSB at small $J_{\mathrm K}$.
    }
    \label{fig:4s4c}
\end{figure}

Here we illustrate this physics in a four-site cluster Kondo model, with one local moment and one conduction electron carrying spin degrees of freedom on each site. 
This model has nearest-neighbor antiferromagnetic Heisenberg coupling $J$ between the local moments, a nearest-neighbor hopping amplitude $t$ between the conduction electrons, and an onsite Kondo coupling $J_{\mathrm{K}} \hat{\mathbf{S}}_i \cdot \hat{c}^\dagger_i \frac{\sigma}{2}\hat{c}_i$.
A schematic of the model is shown in Fig.~\ref{fig:4s4c}(a).

We study the nQFI of the operator $\hat{O}=\sum_i(-)^i (\hat{S}^z_i-\hat{n}_{i\uparrow}+\hat{n}_{i\downarrow})$ for both the full system and the subsystem restricted to local moments. 
The model is solved by exact diagonalization for $t/J=0.1$, and varying $J_{\mathrm K}$; the resulting nQFIs are shown in Fig.~\ref{fig:4s4c}(b). 
As $J_{\mathrm K}$ increases, the nQFI of the local moment operator 
$\sum_i(-)^i\hat{S}^z_i$ (or, equivalently, $\sum_i(-)^i\hat{S}^x_i$) decreases continuously, signaling the crossover from a finite-size version of the antiferromagnetic ground state \cite{footnote_four_site} to a nonmagnetic Kondo singlet state. 
This is reminiscent to what happens to the QFI in a two-impurity Kondo model \cite{Wuttig2026Probing}, which captures a similar evolution of the ground state in that model \cite{Jones-Varma-Wilkins_prl88,Affleck-Ludwig_prb1995}.
By contrast, the nQFI of the full system (local moments and conduction electrons) develops a pronounced maximum at intermediate $J_{\mathrm K}$.

To simulate the effect of a SSB, we apply a staggered training field, $\sum_i(-)^i h\hat{S}^z_i$. 
In this case, the nQFI of $\sum_i(-)^i\hat{S}^z_i$ is substantially reduced, due to an excitation gap induced by the staggered field.
Conversely, the nQFI of $\sum_i(-)^i\hat{S}^x_i$ is not much changed from its $h=0$ counterpart, as the field $h$ has a minimal effect on thetransverse spin excitations. 
Thus, the reduction of the nQFI for $\sum_i(-)^i\hat{S}^x_i$ with the Kondo coupling captures the finite-size precursor of the conduction electrons causing a decay of the magnons and eventually suppressing the inter-local-moment correlations. 
As such, this effect is expected to persist even in the thermodynamic limit.
For further details about this model, see Sec.~\ref{appsec:4site-kondo} of the SM \cite{supplemental_material}.
Our analysis provides a new perspective on the physics of cluster Kondo models. 
It sets the stage for further in-depth analysis of such models to bridge the evolution from the single-impurity Kondo problem to the dense Kondo lattice systems, as well as for the universality of nQFI when the SSB is suppressed by either competing channels of couplings, as studied here, or competing interactions.

{\it \color{blue} Discussion}---
Several comments are in order.
First, although inequality (\ref{eqn:qfi-inequality}) only provides a lower bound for nQFI in SSB states, it also provides physical insights into understanding the QFI for other states.
In Fermi liquids, for instance, particle-hole excitations with $q < 2k_F$ extend to zero energy, yielding a vanishing nQFI lower bound.
Indeed, Ref.~\cite{Wang2025Local} showed that the nQFI of local fermion bilinear operators in a free Fermi gas is {\it upper} bounded by unity.
While repulsive interactions can slightly increase this value, the nQFI in a Fermi liquid still shows no growing tendency.
The lower bound from our approach elucidates this result.

Second, our findings provide useful guidance for finite-size numerical and future quantum simulation studies of quantum many-body systems. 
In numerical simulations, this lower bound offers an analytical reference for examining finite-size systems and assessing how their properties evolve toward the thermodynamic limit. 
Similarly, our results could also provide a useful benchmark for ground-state preparation in future quantum simulation experiments, offering a way to assess how closely the prepared states approach the expected ground states through measurements of the relevant correlation functions.

Finally, the validity of the proof of Goldstone's theorem reviewed in the SM \cite{supplemental_material} depends on several subtle assumptions of the corresponding continuous symmetry.
One of these assumptions is the commutation relation between the total charge $\hat{Q}$ and the translation operators.
Violation of such assumption could either lead to different coupling between Goldstone modes and other degrees of freedom~\cite{Oganesyan2001Quantum, Watanabe2014Criterion}, or even lead to the absence of gapless excitations such as in quantum breakdown models \cite{Hu2025Bosonic, Hu2025Quantum, Lian2026Spin}.
Another interesting situation arises when there is a {\it weak explicit symmetry breaking}, for example, due to a small spin-orbit coupling, leading to {\it pseudo-Goldstone modes} with narrow gaps.
Understanding how the nQFI characterizes such pseudo-Goldstone modes, as well as the more exotic symmetry-breaking scenarios discussed above, represents a worthwhile direction for future research.

{\it \color{blue} Conclusion}---
We have investigated the multi-partite entanglement in quantum systems with a spontaneous breaking of a continuous symmetry.
We derived a rigorous lower bound for the normalized quantum Fisher information.
Our finding established a generic connection between the nQFI of the {\it ground state} and the dispersion of {\it excited states} in systems with continuous symmetry breaking, and provides a systematic way to identify local operators which are able to witness large multi-partite entanglement.
The lower bound we have drived provides a guide for numerical studies of finite-size systems, as we illustrated using two types of quantum Heisenberg models in one and two spatial dimensions.
Additionally, using a Kondo cluster model as an exemplary case, we 
demonstrate that an nQFI may be suppressed by competing channels of interactions.
We expect our theoretical results to motivate spectroscopic studies of entanglement witnesses in different types of ordered quantum materials, elucidate the nature of low-energy excitations in realistic systems such as heavy fermion metals, and guide future studies of quantum Fisher information using quantum processors.

\begin{acknowledgments}
{\it Acknowledgments.~}
    We thank Meigan Aronson, Anders Sandvik, Shouvik Sur, Yiming Wang and Ming Yi for useful discussions.
    F.X. also thanks Biao Lian, Shouvik Sur, Chandan Setty for discussion about Goldstone's theorem, and Vaibhav Sharma about DMRG simulation.
    This work has been supported in part by the NSF Grant No.\ DMR-2220603, the Robert A. Welch Foundation Grant No.\ C-1411, and the Vannevar Bush Faculty Fellowship ONR-VB N00014-23-1-2870.
    F.X. is supported by the Gordon and Betty Moore Foundation through Grant GBMF14251 to the American Chemical Society for the ACS-Moore Postdoctoral Bridge Award in Quantum Materials, and was partially supported by the Rice Academy of Fellows program.
    Q.S. acknowledges the support and hospitality from Harvard University's Radcliffe Institute for Advanced Study (through a Radcliffe Fellowship) and Physics Department during the 2026-2027 academic year.
    The majority of the computational calculations have been performed on the Shared University Grid at Rice funded by NSF under Grant No.~EIA-0216467, a partnership between Rice University, Sun Microsystems, and Sigma Solutions, Inc., the Big-Data Private-Cloud Research Cyberinfrastructure MRI-award funded by NSF under Grant No.~CNS-1338099, and the Advanced Cyberinfrastructure Coordination Ecosystem: Services \& Support (ACCESS) by NSF under Grant No.~DMR170109.
    F.X., Y.F. and Q.S. acknowledge the hospitality of the Aspen Center for Physics, which is supported by NSF grant No.~PHY-2210452.
    Google's generative artificial intelligence tool, Gemini, was used to assist in identifying and understanding the relevant application programming interfaces (APIs) of the  \verb|ITensors.jl| package.
    The resulting DMRG calculations were benchmarked against the ED results independently obtained by the authors, as presented in Sec.~\ref{appsec:ed-dmrg} of the SM \cite{supplemental_material}.
\end{acknowledgments}

\bibliography{reference.bib}
\bibliographystyle{apsrev4-2}

\onecolumngrid
\begin{center}
\textbf{\large End Matter}
\end{center}
\twocolumngrid

{\it \color{blue} Brief outline of QFI}---
Here we expand on the quantum Fisher information in the setting of a quantum lattice system.
The QFI of a {\it pure state} $\varphi$ associated with an operator $\hat{O}_\vq$ is defined as:
\begin{equation}
    F_Q\left(\varphi, \hat{O}_\vq\right) = 4 \left(\langle \varphi | \hat{O}_{-\vq} \hat{O}_{\vq} | \varphi \rangle - \left| \langle \varphi| \hat{O}_\vq |\varphi \rangle\right|^2\right)\,.
\end{equation}
The probe operator has the form of $\hat{O}_{\vq} = \sum_{\vcr} \hat{O}_{\vcr}e^{i\vq\cdot\vcr}$, in which $\hat{O}_\vcr$ is a {\it local} Hermitian operator acting within unit cell $\vcr$, thereby defining the multi-partition of the Hilbert space.

The QFI is related to the multi-partite entanglement of the state $\varphi$.
In particular, if this state $\varphi$ can be written as a product state of entangled subsystems, then one can define the {\it entanglement depth} $m$ as the size of the largest subsystem that is entangled within itself but disentangled from the rest of the whole system.
The normalized QFI, defined as follows, is {\it upper} bounded by the entanglement depth \cite{Hyllus2012Fisher, Toth2012Multipartite} through the following inequality:
\begin{equation}
    {\rm nQFI} \equiv \frac{F_Q}{N_C (h_{\rm max} - h_{\rm min})^2} \leq m\,.
\end{equation}
where $h_{\rm min}$ and $h_{\rm max}$ are the minimum and maximum eigenvalues of the local operators $\hat{O}_\vcr$, and $N_C$ is the number of unit cells in the whole system.
The nQFI serves as a lower bound for the entanglement depth, thus acting as an ``{\it entanglement witness.}''

QFI in condensed matter physics settings can be measured experimentally. 
In a quantum material system at zero temperature, as a variance it can naturally be computed from the the dissipative part of the dynamical susceptibility of the operator $\hat{O}_\vq$ as dictated by causality. Indeed, this relation takes the following form \cite{Hauke2016Measuring}:
\begin{equation}
    F_Q\left(\Psi_G, \hat{O}_\vq\right) = \frac{4}{\pi} \int_0^{+\infty} d\omega\,{\rm Im}\chi_{\hat{O}_\vq}(\omega)\,,
\end{equation}
in which $\chi_{\hat{O}_\vq}$ is defined as:
\begin{equation}
    \chi_{\hat{O}_\vq} = -i \int_0^{+\infty} dt\,e^{i\omega t} \langle \Psi_G| \left[ \hat{O}_{-\vq}(t), \hat{O}_{\vq} \right] |\Psi_G\rangle\,.
\end{equation}
Here $\hat{O}_{-\vq}(t) = e^{-i\hat{H}t} \hat{O}_{-\vq} e^{i\hat{H}t}$ is the time-dependent operator in Heisenberg picture.
At nonzero temperatures, the conversion involves a kernal that filters out the thermal fluctuations and retains only the quantum correlations \cite{Hauke2016Measuring}.
The dissipative part of the dynamical susceptibility is measurable by spectroscopical methods, such as inelastic neutron scattering \cite{Scheie2024Proximate, Fang2025Amplified, Mazza2026Quantum} and
resonant inelastic X-ray scattering \cite{Ren2024Witnessing,TenHuisen-PRX26}.

\onecolumngrid
\clearpage

\beginsupplement
\section*{Supplemental Material}
\setcounter{secnumdepth}{3}

\tableofcontents

\section{Outline of the supplemental material}

We start with a brief outline of the supplemental material.
Secs.~\ref{appsec:goldstone-proof} and \ref{appsec:ssb-qfi} establish the formal theory about the excitations and quantum Fisher information in spontaneous symmetry breaking states.
In Sec.~\ref{appsec:goldstone-proof}, we review the notion of spontaneous symmetry breaking, and summarize the proof of the Goldstone's theorem.
In Sec.~\ref{appsec:ssb-qfi}, we discuss the concept of quantum Fisher information and its connection to multi-partite entanglement witness.
We will also prove a rigorous {\it lower bound} on the quantum Fisher information in spontaneous symmetry broken phases by using the tools we have established in Sec.~\ref{appsec:goldstone-proof}.

Secs.~\ref{appsec:linear-spin-wave} and \ref{appsec:ed-dmrg} are about the models calculation involved in the main text.
In Sec.~\ref{appsec:linear-spin-wave}, we discuss the linear spin wave approximation and its application to the comb lattice and square lattice antiferromagnetic Heisenberg models.
In Sec.~\ref{appsec:ed-dmrg}, we outline the procedure of density matrix renormalization group (DMRG) and exact diagonalization analysis of both models, and present extra numerical results.
Finally, in Sec.~\ref{appsec:4site-kondo}, we discuss the detail of the numerical calculation of the four-site Kondo cluster model.

\section{Proof of Goldstone's theorem}\label{appsec:goldstone-proof}

Goldstone's theorem \cite{Goldstone1961Field, Goldstone1962Broken, Wagner1966Long, Landau1981Energy, Stringari1994Spin} is one of the most important results in interacting quantum field theory and quantum many-body physics.
It provides a nonperturbative connection between the property of ground state and excitation spectrum.
Application of this theorem spans from fundamental particle physics to condensed matter physics.
The theorem is usually formulated as follows:
\begin{quote}
\textit{
    For a translation invariant Hamiltonian with a \textbf{continuous} symmetry group generated by Hermitian operators, if there exist a ground state that breaks these continuous symmetries,  there must be gapless excitations in the spectrum of the system.
}
\end{quote}
In fact, the validity of the theorem also requires several other subtle conditions, such as the locality of the Hamiltonian; there are constraints on the form of the continuous symmetry itself as well.
In the following, we provide a detailed review of the proof of the Goldstone's theorem for lattice models based on the formalism adapted in Ref.~\cite{Watanabe2024Critical}.
Throughout the proof, these subtle conditions and constraints will also become clear gradually.

\subsection{Translation invariant local Hamiltonian}

Here we assume that our main focus is for interacting models defined on a $d$-dimensional periodic lattice, whose Bravais lattice basis vectors are denoted as $\mathbf{a}_1, \mathbf{a}_2, \cdots, \mathbf{a}_d$.
A generic Hamiltonian can be written in the following form:
\begin{equation}\label{eqn:local-hamiltonian}
    \hat{H} = \sum_{\vcr} \hat{h}_\vcr\,,
\end{equation}
where $\hat{h}_\vcr$ is a local operator, and $\vcr$ stands for the Bravais lattice (unit cell) index.
The operator $\hat{h}_\vcr$ is {\it local} in the sense that it only contains operators acting on a finite number of unit cells around the unit cell labeled by $\vcr$.
For later convenience, we denote the spectral norm of $\hat{h}_\vcr$, i.e., the largest singular value, as $||\hat{h}_\vcr||_S$, which is a finite number independent of the system size.
It characterizes the ``local magnitude'' of the Hamiltonian.
The Hamiltonian possesses translation symmetry, meaning that the local terms of the Hamiltonian satisfy the following relation:
\begin{equation}
    \hat{h}_{\vcr + \vcr'} = \hat{\mathcal{T}}_{\vcr'} \hat{h}_\vcr \hat{\mathcal{T}}_{\vcr'}^{-1}\,,
\end{equation}
where $\hat{\mathcal{T}}_{\vcr'}$ is the translation operator that shifts the system by $\vcr'$.
Since the Hamiltonian is translation invariant, every eigenstate of $\hat{H}$ can be chosen to be a simultaneous eigenstate of the translation operator:
\begin{align}
    \hat{H} | n\rangle &= E_n | n\rangle\,,\\
    \hat{\mathcal{T}}_\vcr | n\rangle &= e^{-i \mathbf{K}_n \cdot \vcr} | n\rangle\,.
\end{align}
We denote the set of eigenstates with the lowest energy $E_G$ as the ground state manifold $\mathcal{G}$, and the rest of the eigenstates as the excited states $\mathcal{E}$:
\begin{align}
    \mathcal{G} =& \left\{ n \Big{|} \hat{H} |n\rangle = E_G |n\rangle \right\}\,,\\
    \mathcal{E} =& \left\{ n \Big{|} \hat{H} |n\rangle = E_n |n\rangle,~~~ E_n > E_G \right\}\,,
\end{align}
where $E_G$ is the ground state energy.
In particular, we denote the collection of all ground (excited) states with momentum $\mathbf{K}$ as $\mathcal{G}_\mathbf{K}$ ($\mathcal{E}_\mathbf{K}$), which is a subset of $\mathcal{G}$ ($\mathcal{E}$):
\begin{align}
    \mathcal{G}_\mathbf{K} =& \left\{ n \in \mathcal{G} \Big{|} \hat{\mathcal{T}}_\vcr |n\rangle = e^{-i \mathbf{K} \cdot \vcr} |n\rangle \right\}\,,\\
    \mathcal{E}_\mathbf{K} =& \left\{ n \in \mathcal{E} \Big{|} \hat{\mathcal{T}}_\vcr |n\rangle = e^{-i \mathbf{K} \cdot \vcr} |n\rangle \right\}\,.
\end{align}
In particular, the ground state manifold is the subspace spanned by all the states in $\mathcal{G}$, i.e., for any state $\psi \in {\rm Span}(\mathcal{G})$, we have $\hat{H} |\psi\rangle = E_G |\psi\rangle$.

\subsection{Continuous global symmetry and continuity equation}\label{appsec:continuity-equation}

Suppose the Hamiltonian of a system is invariant under a symmetry group $G$, which is generated by Hermitian operators $\hat{Q}^{(\mu)}$.
As such, group elements of $G$ can be written as:
\begin{equation}
    \hat{U}(\bm{\theta}) = \exp\left(i \sum_{\mu} \theta_\mu \hat{Q}^{(\mu)}\right) \in G\,.
\end{equation}
The Hamiltonian being symmetric under group $G$ means that it commute with all of its generators $\hat{Q}^{(\mu)}$.
However, the Goldstone's theorem does not apply to generic continuous global symmetries.
For the theorem to apply, there {\it must} exist corresponding local {\it charge density} and {\it current density} operators, which satisfy the {\it continuity equation}.
In the following, we will show that the key requirements for the validity of the Goldstone's theorem are:
\begin{itemize}
    \item the symmetry generator must be a summation of local charge density operators, i.e., we can write the generator as:
    \begin{equation}
        \hat{Q}^{(\mu)} = \sum_{\vcr} \hat{\rho}_\vcr^{(\mu)}\,,
    \end{equation}
    where $\hat{\rho}_\vcr^{(\mu)}$ is a local operator with finite support around the unit cell $\vcr$.
    We also require these local charge density operators commutes with each other, i.e., $[\hat{\rho}^{(\mu)}_{\vcr}, \hat{\rho}^{(\mu)}_{\vcr'}] = 0$.

    \item the local charge density operators are related via the translation operator, similar to the local terms of the Hamiltonian, i.e., we have:
    \begin{equation}
        \hat{\rho}_{\vcr + \vcr'}^{(\mu)} = \hat{\mathcal{T}}_{\vcr'} \hat{\rho}_\vcr^{(\mu)} \hat{\mathcal{T}}_{\vcr'}^{-1}\,,
    \end{equation}
    and it obviously guarantees that $[\hat{Q}^{(\mu)}, \hat{\mathcal{T}}_\vcr] = 0$ for any $\vcr$;

    \item and the charge operator should commute with the local terms of the Hamiltonian, i.e., we have:
    \begin{equation}\label{eqn:commute-loc-hamiltonian}
        \left[\hat{Q}^{(\mu)}, \hat{h}_\vcr \right] = 0\,.
    \end{equation}
    This seems to be a stronger condition than simply requiring the Hamiltonian to commute with the generators.
    It is necessary for the definition of a well-behaved current operator as we will see in the following paragraphs.

\end{itemize}
The first two conditions are natural requirements for continuous symmetries in a translation invariant system with local Hamiltonian.
However, the third condition is more subtle, which is usually satisfied in many widely studied models, but it cannot be directly derived from the first two conditions.
In fact, this condition is satisfied for many physically relevant models, including the global $SU(2)$ spin rotation symmetries in all Heisenberg models, and the $U(1)$ symmetry associated with the total particle number conservation in generic interacting fermionic lattice systems.

The existence of the local charge density operator $\hat{\rho}_\vcr^{(\mu)}$ allows us to define the current density through the continuity equation.
In continuous space, the classical continuity equation can be written as:
\begin{equation}
    \frac{\partial \rho(\mathbf{x})}{\partial t} + \bm{\nabla} \cdot \mathbf{j}(\mathbf{x}) = 0\,,
\end{equation}
which describes the the flow of the charge density through the divergence of the current density.
For translation invariant systems, it is usually convenient to work in the Fourier space, where many physical quantities become ``diagonal.''
The continuity equation in the Fourier space can be written as:
\begin{equation}
    \frac{\partial \rho_\vq}{\partial t} + i \vq \cdot \mathbf{j}_\vq = 0\,.
\end{equation}
Now we consider the quantum version of this equation, which can be used to properly define the current operator.
We first write the charge density operator in Fourier space as:
\begin{align}
    \hat{\rho}^{(\mu)}_\vq = \sum_{\vcr} \hat{\rho}^{(\mu)}_{\vcr} e^{-i\vq \cdot \vcr}\,,
\end{align}
It is obvious to show that the charge density operator in Fourier space satisfies $\hat{\rho}_\vq^{(\mu)\dagger} = \hat{\rho}_{-\vq}^{(\mu)}$.
In particular, the zero-momentum component of the local charge density is just the global generator itself, i.e., $\hat{\rho}^{(\mu)}_{\vq = \mathbf{0}} = \hat{Q}^{(\mu)}$.
Then, by using the continuity equation and the Heisenberg equation of motion, the current operators in the Fourier space can be defined as:
\begin{equation}\label{eqn:continuity-equation}
    \vq \cdot \hat{\mathbf{j}}^{(\mu)}_{\vq} = \left[\hat{\rho}^{(\mu)}_\vq, \hat{H}\right]\,,
\end{equation}
and obviously the Hermitian conjugate of the current operator also satisfies $\hat{\mathbf{j}}^{(\mu)\dagger}_\vq = \hat{\mathbf{j}}^{(\mu)}_{-\vq}$.
In general, for a Hamiltonian with form of Eq.~(\ref{eqn:local-hamiltonian}), we can derive the form of the current operator as:
\begin{align}
    \vq \cdot \hat{\mathbf{j}}_{\vq}^{(\mu)} =& \left[\hat{\rho}_\vq^{(\mu)}, \hat{H}\right] \nonumber\\
    =& \sum_{\vcr} \sum_{\bm{\delta}} e^{-i \vq \cdot (\vcr + \bm{\delta})} \left[\hat{\rho}_{\vcr' + \vcr}^{(\mu)}, \hat{h}_{\vcr}\right] \nonumber\\
    =& \sum_{\vcr} e^{-i\vq\cdot\vcr} \sum_{\bm{\delta}} e^{-i\vq\cdot \bm{\delta}} \left[\hat{\rho}^{(\mu)}_{\vcr + \bm{\delta}}, \hat{h}_{\vcr}\right]\,,
\end{align}
where both $\vcr$ and $\bm{\delta}$ are Bravais lattice vectors.
Due to the locality of the operators $\hat{h}_\vcr$ and $\hat{\rho}^{(\mu)}_\vcr$, the commutator $[\hat{\rho}^{(\mu)}_{\vcr+\bm{\delta}}, \hat{h}_{\vcr}]$ will vanish if the supports of operators $\hat{\rho}^{(\mu)}_{\vcr + \bm{\delta}}$ and $\hat{h}_{\vcr}$ have no overlap.
Since there are only terms with small $\bm{\delta}$ involved in the summation, one can perform the long wave length expansion to $e^{-i\vq\cdot \bm{\delta}}$:
\begin{align}
    \vq \cdot \hat{\mathbf{j}}_\vq^{(\mu)} \approx & \sum_{\vcr} e^{-i\vq\cdot \vcr} \sum_{\bm{\delta}} (1 - i \vq \cdot \bm{\delta}) \left[\hat{\rho}_{\vcr + \bm{\delta}}^{(\mu)}, \hat{h}_{\vcr}\right] \nonumber \\
    =& -i \vq \cdot \sum_{\vcr} e^{-i\vq \cdot \vcr} \sum_{\bm{\delta}} \bm{\delta}\left[\hat{\rho}_{\vcr + \bm{\delta}}^{(\mu)}, \hat{h}_{\vcr}\right]\,,
\end{align}
where the $0$-th order term in the Taylor expansion vanishes due to the third requirement for the symmetry generator shown in Eq.~(\ref{eqn:commute-loc-hamiltonian}).
This indeed gives us the form of the current operator in the long wave length limit in both Fourier space and real space:
\begin{align}
    \hat{\mathbf{j}}^{(\mu)}_\vq =& \sum_{\vcr} e^{-i\vq \cdot \vcr} \hat{\mathbf{j}}_\vcr^{(\mu)}\,, \label{eqn:def-jq} \\
    \hat{\mathbf{j}}^{(\mu)}_\vcr =& -i\sum_{\bm{\delta}} \bm{\delta} \left[\hat{\rho}_{\vcr + \bm{\delta}}^{(\mu)}, \hat{h}_{\vcr}\right]\,. \label{eqn:def-jr}
\end{align}

There are several other important points that we need to emphasize in the definition of the current operator:
\begin{itemize}
    \item For lattice systems, the current operator in this context is only defined in the long wave length limit, i.e., we only consider wave vectors which satisfies $q\delta_s \ll 1$.
    Here $\delta_s$ is some short-distance vector much smaller than the system size, which characterizes the locality of the Hamiltonian.

    \item Although the current operator defined above is only valid with a nonzero wave vector $\vq$, we can still define the operator at zero wave vector by properly taking the limit $\vq \rightarrow \mathbf{0}$:
    \begin{equation}\label{eqn:def-j0}
        \hat{\mathbf{j}}^{(\mu)}_{\vq = \mathbf{0}} \equiv \lim_{\vq \to \mathbf{0}}\hat{\mathbf{j}}_\vq^{(\mu)} = -i \sum_{\vcr} \sum_{\bm{\delta}} \bm{\delta} \left[\hat{\rho}_{\vcr + \bm{\delta}}^{(\mu)}, \hat{h}_{\vcr}\right]\,.
    \end{equation}
    The current operator defined in this way is clearly composed of local operators which have regulated magnitude.
    This is a crucial condition for the proof of the Goldstone's theorem as we will see later.
    The fact that the current operator is local and well-behaved is a direct consequence of the third requirement in Eq.~(\ref{eqn:commute-loc-hamiltonian}).
    The violation of such condition might lead to ill-defined local current operators.

    \item Another key feature of the real space current operator $\hat{\mathbf{j}}_\vcr^{(\mu)}$ is that it preserves the total charge associated with the operator $\hat{Q}^{(\mu)}$.
    This can be shown by evaluating the commutator explicitly:
    \begin{align}
        \left[\hat{\mathbf{j}}^{(\mu)}_\vcr, \hat{Q}^{(\mu)}\right] =& -i \sum_{\bm{\delta}} \bm{\delta} \left[ \left[\hat{\rho}_{\vcr + \bm{\delta}}^{(\mu)}, \hat{h}_\vcr\right], \hat{Q}^{(\mu)}\right] \nonumber \\
        =& -i\sum_{\bm{\delta}} \bm{\delta} \left( \left[\hat{\rho}^{(\mu)}_{\vcr + \bm{\delta}}, \hat{Q}^{(\mu)}\right] \hat{h}_{\vcr} + \hat{\rho}_{\vcr + \bm{\delta}}^{(\mu)} \left[\hat{h}_\vcr, \hat{Q}^{(\mu)}\right] - \left[\hat{h}_\vcr, \hat{Q}^{(\mu)}\right] \hat{\rho}^{(\mu)}_{\vcr + \bm{\delta}} - \hat{h}_\vcr \left[\hat{\rho}_{\vcr + \bm{\delta}}, \hat{Q}^{(\mu)}\right]\right) \nonumber \\
        =& \mathbf{0}\,, \label{eqn:j-Q-commutator}
    \end{align}
    where we have used the first and third requirements of the local charge operators introduced above.
    This condition will also be crucial for the proof of the Goldstone's theorem.

    \item For continuum system whose translation symmetry is a continuous group, the current operator can be defined for any $\vq$ without any ambiguity.
    For example, for nonrelativistic fermions with mass $m$, the Hamiltonian has the form of:
    \begin{equation}
        \hat{H} = \sum_{\vk \sigma} \frac{k^2}{2m} \hat{c}^\dagger_{\vk \sigma} \hat{c}_{\vk \sigma} + \hat{H}_{\rm int}\,,
    \end{equation}
    in which $\hat{c}^\dagger_{\vk \sigma}$ is the fermion creation operator in the momentum space.
    The corresponding current operator associated with the total particle number conservation can be defined as:
    \begin{equation}
        \hat{\mathbf{j}}_{\vq} = \sum_{\vk \sigma} \frac{\left(\vk + \vq/2\right)}{m} \hat{c}^\dagger_{\vk \sigma} \hat{c}_{\vk + \vq \sigma} \,,
    \end{equation}
    which satisfies the form of Eq.~(\ref{eqn:continuity-equation}) for any $\vq$.
\end{itemize}

The local charge density and current operators are important characteristics of the given continuous symmetry, and they are also crucial for the validity of the Goldstone's theorem.

\subsection{Symmetry breaking order parameter}

Up till now, we have not yet properly defined the meaning of {\it spontaneous symmetry breaking}.
For a continuous symmetry associated with the generator $\hat{Q}^{(\mu)}$, if there exists a $\Psi_G \in {\rm Span}(\mathcal{G})$, such that:
\begin{equation}\label{eqn:symmetry-breaking-condition}
    i\lambda_\mathbf{0} = \langle \Psi_G | \left[\hat{Q}^{(\mu)}, \hat{X}_{\vcr=\mathbf{0}}\right] | \Psi_G\rangle \neq 0\,,
\end{equation}
then we say that the symmetry associated with $\hat{Q}^{(\mu)}$ is spontaneously broken.
The real number $\lambda_\mathbf{0}$ is the {\it order parameter}, which characterizes the symmetry-breaking effect.
Here, the operator $\hat{X}_{\vcr=\mathbf{0}}$ is some local Hermitian operator with a finite support in real space around the origin, that does {\it not} commute with the generator $\hat{Q}^{(\mu)}$.

It is obvious that this cannot be realized if the ground state manifold is nondegenerate.
The proof is straightforward: if the ground state is nondegenerate, then it must also be an eigenstate of the generator $\hat{Q}^{(\mu)}$, simply because $\hat{Q}^{(\mu)}|\Psi_G\rangle$ is also an eigenstate with the same energy, which must be proportional to $|\Psi_G\rangle$ due to the nondegeneracy of the ground state.
In such case, the value of $\lambda_\mathbf{0}$ must vanish.
Equivalently, if the order parameter $\lambda_\mathbf{0}$ is nonzero, then the ground state manifold must be degenerate.

Note that the order parameter is generally neither given by the local operator $\hat{X}_{\vcr=\mathbf{0}}$, nor the local charge density operator $\hat{\rho}_\vcr^{(\mu)}$.
As an example, we can consider ferromagnetic Heisenberg model, whose Hamiltonian is given by:
\begin{equation}
    \hat{H} = -J \sum_{\langle ij \rangle} \hat{\mathbf{S}}_{i} \cdot \hat{\mathbf{S}}_{j}\,,
\end{equation}
where $J > 0$ corresponds to a ferromagnetic interaction, and $\hat{\mathbf{S}}_{i}$ is the spin operator at site $i$, and $\langle ij\rangle$ stands for the nearest neighbor pairs of sites.
The fully polarized state along $z$-axis $|\Psi_G\rangle = |\uparrow \uparrow \cdots \uparrow\rangle$ is an exact ground state of this model.
Naturally, one would expect the order parameter to be the local magnetic moment along the $z$-direction.
In the mean time, total spin operator along the $z$-axis is also a generator of the continuous symmetry.
One may mistakenly consider the order parameter as given by the ground state expectation value of the local charge density operator associated with the symmetry generators.
However, in this case, the symmetries being broken are generated by the total spin operators along the $x$ and $y$-directions, instead of the total spin operator along the $z$-direction.
The correct interpretation of the magnetic moment along $z$-axis is that it is the order parameter to diagnose the symmetry breaking of the total spin operator along $x$-axis (or $y$-axis), with the local operator $\hat{X}_{\vcr=\mathbf{0}}$ being chosen as $\hat{S}^y_{\vcr = \mathbf{0}}$ (or $-\hat{S}^x_{\vcr = \mathbf{0}}$):
\begin{align}
    \lambda_\mathbf{0} &= -i \langle\Psi_G |\left[\sum_\vcr \hat{S}^x_{\vcr}, \hat{S}^y_{\vcr = \mathbf{0}}\right]|\Psi_G \rangle = \langle \Psi_G | \hat{S}^z_{\vcr=\mathbf{0}} | \Psi_G \rangle\,,\\
    \lambda_\mathbf{0} &= -i \langle \Psi_G |\left[\sum_\vcr \hat{S}^y_{\vcr}, -\hat{S}^x_{\vcr = \mathbf{0}}\right] |\Psi_G\rangle = \langle \Psi_G | \hat{S}^z_{\vcr=\mathbf{0}} | \Psi_G \rangle\,,
\end{align}
while the order parameter being identical to one of the local charge generators is just a coincidence in the case of Heisenberg ferromagnet.
In general, the order parameter can be completely different operator from any of the local charge density operators.
Besides, we note that the choice of $\hat{X}_{\vcr=\mathbf{0}}$ is rather arbitrary, as long as the corresponding value of $\lambda_\mathbf{0}$ can detect the symmetry breaking.
In practice, one needs to choose a proper $\hat{X}_{\vcr=\mathbf{0}}$ to make $\lambda_\mathbf{0}$ identical to the order parameter with intuitive physical meaning.

\begin{figure}[t]
    \centering
    \includegraphics[width=0.5\linewidth]{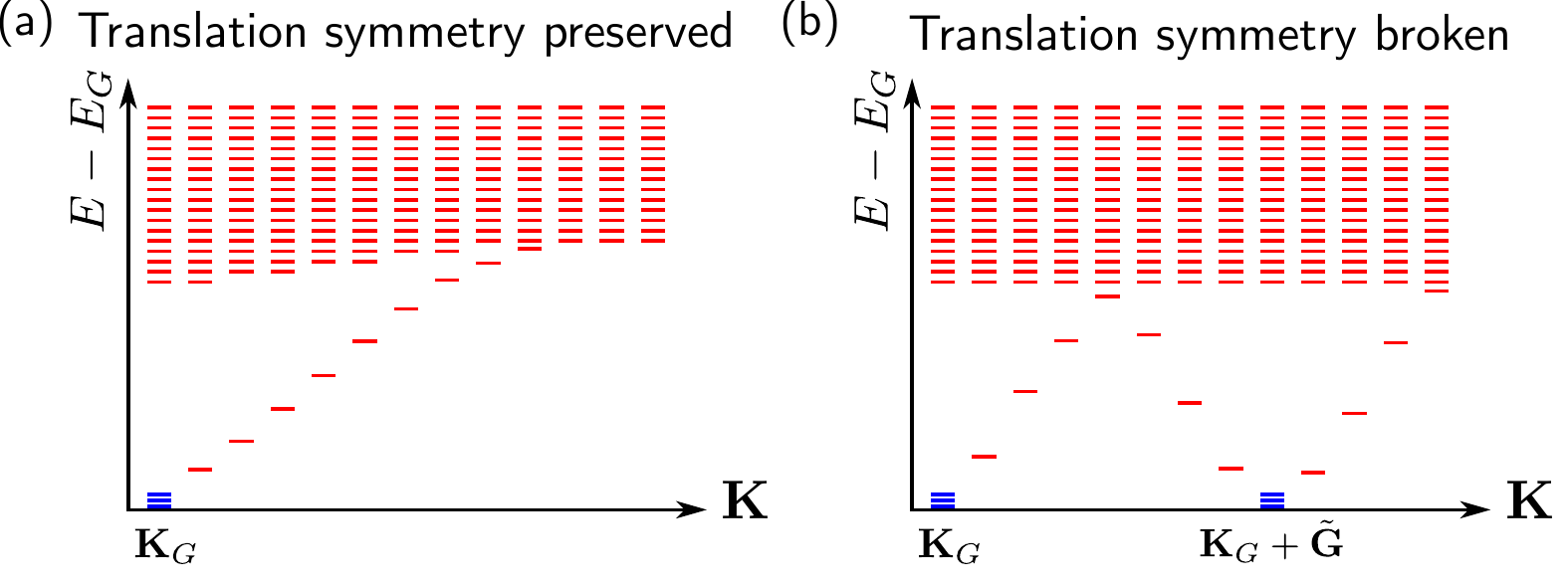}
    \caption{(a) The schematic representation of a spontaneous breaking of a continuous symmetry with the translation symmetry being preserved.
    Typical examples includes ferromagnetic ordered states and superfluid states.
    (b) The schematic representation of a spontaneous breaking of a continuous symmetry accompanied by a lattice translation symmetry breaking.
    N\'eel order on square lattice belongs to this category.
    By choosing a properly enlarged unit cell (and corresponding folded Brillouin zone), this case becomes equivalent to case (a).
    In both panels, the ground state manifold is represented by blue markers, while excited states are represented by red markers.
    }
    \label{fig:spectrum-sketch}
\end{figure}

\subsection{Goldstone's theorem with translation symmetry preserved}

Provided that the ground state manifold must be degenerate, we can then consider several possible scenarios for the symmetry breaking.
The first one is the case where the translation symmetry is not broken, i.e., any state in the ground state manifold $|\Psi_G\rangle$ is still an eigenstate of the translation operator with the same momentum quantum number ${\mathbf{K}}_G$.
If two different states from the ground state manifold carry different momentum quantum numbers, then their superposition will no longer be an eigenstate of the translation operator, which contradicts with the translation symmetry preserving assumption.
Therefore, in such case, we expect that all states in the ground state manifold should carry the {\it same} momentum quantum number.
Hence, with the translation symmetry being preserved, any eigenstate whose momentum is {\it not} $\mathbf{K}_G$ must be an excited state.
A typical spectrum structure of such scenario is shown in Fig.~\ref{fig:spectrum-sketch}(a).

In fact, such scenario becomes possible when $\hat{Q}^{(\mu)}$ commutes with the translation operator.
As argued previously, if the symmetry associated with $\hat{Q}^{(\mu)}$ is spontaneously broken, then $|\Psi_G\rangle$ is not an eigenstate of $\hat{Q}^{(\mu)}$.
Other degenerate states within the ground state manifold have to be generated by applying the unitary transformation $\hat{U}(\bm{\theta}) = e^{i \sum_\mu \theta_\mu \hat{Q}^{(\mu)}}$ on the chosen ground state $|\Psi_G\rangle$.
Since the translation operators commute with the symmetry generators, it is obvious that all states with the form of $e^{i\sum_\mu \theta_\mu \hat{Q}^{(\mu)}}|\Psi_G\rangle$ will have the same momentum eigenvalue as the state $|\Psi_G\rangle$.

To explore the property of the excitation spectrum, we can consider the lowest excitation energy among all the excited states with momentum $\mathbf{K}_G \pm \vq$ for small $\vq$.
For notation convenience, we denote this quantity as $\Delta(\vq)$, which is defined as $\Delta(\vq) = \min_{n \in \mathcal{E}_{\mathbf{K}_G \pm \vq}} (E_n - E_G)$.
If we are able to show that $\Delta(\vq)$ is upper bounded by a finite value that vanishes in the long wave length limit, then we prove the existence of gapless excitations, which is the main statement of the Goldstone's theorem.

Inspired by the single mode approximation idea in the context of Helium superfluid \cite{Bijl1940Lowest,Feynman1954Atomic,Feynman1956Energy}, we consider the {\it twisted order parameter} defined as follows:
\begin{equation}\label{eqn:twisted-order-parameter-def}
    i\lambda_\vq = \frac{1}{N_C}\langle \Psi_G | \left[\hat{\rho}_\vq^{(\mu)}, \hat{X}_{-\vq} \right] | \Psi_G \rangle\,,
\end{equation}
in which $\hat{X}_{-\vq} = \sum_{\vcr} e^{i\vq\cdot \vcr} \hat{X}_\vcr$ is the Fourier transformation of the local operator $\hat{X}_{\vcr}$.
By applying the charge density operator $\hat{\rho}_\vq^{(\mu)}$ onto the ground state $|\Psi_G\rangle$, it leads to a nonvanishing overlap with the low-energy excited states with momentum $\mathbf{K}_G \pm \vq$.
More precisely, it is easy to prove that:
\begin{align}
    & \langle n | \hat{\rho}_\vq^{(\mu)} | \Psi_G\rangle \neq 0~~\text{only when}~~ \hat{\mathcal{T}}_\vcr |n\rangle = e^{-i(\mathbf{K}_G - \vq)\cdot \vcr} |n\rangle \,;\\
    & \langle \Psi_G | \hat{\rho}_\vq^{(\mu)} | n \rangle \neq 0~~\text{only when}~~ \hat{\mathcal{T}}_\vcr |n\rangle = e^{-i(\mathbf{K}_G + \vq)\cdot \vcr} |n\rangle\,.
\end{align}
Thus, we expect that $\lambda_\vq$ will be a bridge connecting the spontaneous symmetry breaking, characterized by $\lambda_\mathbf{0} = \lambda(\mathbf{0})$, and the low-lying excitations with small momentum $\vq$, characterized by $\Delta(\vq)$.
The {\it Bogoliubov's inequality} is a useful tool to relate the value of $\lambda_\vq$ with the excitation energy $\Delta(\vq)$.
In particular, for any two operators $\hat{C}$ and $\hat{A}$, the Bogoliubov's inequality states that:
\begin{equation}
    \left|\langle \Psi_G|[\hat{C}, \hat{A}^\dagger]|\Psi_G \rangle\right|^2 \leq \frac{1}{\Delta_g} \langle \Psi_G | \left(\hat{A}^\dagger \hat{A} + \hat{A}\hat{A}^\dagger\right) |\Psi_G\rangle \langle \Psi_G | [[\hat{C}, \hat{H}], \hat{C}^\dagger] |\Psi_G\rangle\,,
\end{equation}
in which $\Delta_g$ is the energy gap between the ground state and the lowest excited state that has nonvanishing inner product with $\hat{A} |\Psi_G\rangle$ and $\hat{C} |\Psi_G\rangle$\footnote{We provide a detailed proof of this inequality in Sec.~\ref{appsec:bogoliubov-inequality}.}.
Indeed, the Bogoliubov's inequality is seemingly applicable to $\lambda_\vq$ and give us an upper bound for the excitation gap, since the definition of $\lambda_\vq$ shares a similar form as the left-hand side of the inequality.
But before we apply this inequality to the definition of $\lambda_\vq$ in Eq.~(\ref{eqn:twisted-order-parameter}), it is better to first investigate the property of $\lambda_\vq$ in more detail.

Due to the locality of $\hat{X}_{\vcr}$, we can prove that $\lambda_\vq$ is a continuous function of $\vq$.
By representing the $\hat{\rho}_\vq^{(\mu)}$ using $\hat{\rho}_{\vcr}^{(\mu)}$, we have:
\begin{equation}\label{eqn:twisted-order-parameter}
    i\lambda_\vq = \sum_{\bm{\delta}} e^{i\vq \cdot \bm{\delta}} \langle \Psi_G |\left[ \hat{\rho}_{\vcr=\mathbf{0}}^{(\mu)}, \hat{X}_{\bm{\delta}} \right]| \Psi_G \rangle\,.
\end{equation}
Only the terms with $\bm{\delta}$ close to the support of $\hat{\rho}^{(\mu)}_{\vcr=\mathbf{0}}$ can contribute to the value of $\lambda_\vq$.
This corresponds to a finite number of small $\bm{\delta}$'s with the Fourier factor $e^{-i\vq \cdot \bm{\delta}}$.
Hence, $\lambda_\vq$ must be a continuous function of $\vq$ in small $\vq$ limit, and we have:
\begin{equation}
    \lim_{\vq \rightarrow \mathbf{0}} \lambda_\vq = \lambda_\mathbf{0} \,.
\end{equation}

Now we apply the Bogoliubov's inequality to Eq.~(\ref{eqn:twisted-order-parameter-def}), by choosing $\hat{C} = \hat{\rho}_\vq^{(\mu)}$ and $\hat{A}^\dagger = \hat{X}_{-\vq}$.
Since both of these operators do not commute with the lattice translation operator, they both satisfy $\langle \Psi_G|\hat{\rho}_{\vq}^{(\mu)}|\Psi_G \rangle = 0$ and $\langle \Psi_G | \hat{X}_{-\vq} | \Psi_G\rangle = 0$.
Hence we have:
\begin{equation}\label{eqn:bogoliubov-order-param}
    |\lambda_\vq|^2 \leq \frac{1}{\Delta(\vq)} \left(\frac{1}{N_C} \langle \Psi_G | \left(\hat{X}_{-\vq} \hat{X}_{\vq} + \hat{X}_{\vq} \hat{X}_{-\vq}\right) | \Psi_G\rangle\right) \left(\frac{1}{N_C} \langle \Psi_G | [[\hat{\rho}^{(\mu)}_{\vq}, \hat{H}], \hat{\rho}_{-\vq}^{(\mu)}] |\Psi_G \rangle\right)\,.
\end{equation}
This inequality connects $\lambda_\vq$ and $\Delta(\vq)$ with another two important factors: the first part is the equal-time correlation function of the local operator $\hat{X}$, while the other part is the ground state expectation value of the commutator between the charge density and the current operators (which is given by the commutator between $\hat{H}$ and density operator due to the continuity equation).
We can then apply the Feynman-Bijl bound \cite{Bijl1940Lowest, Feynman1954Atomic, Feynman1956Energy} to the correlation function of $\hat{X}$:
\begin{align}
    \langle \Psi_G | \left(\hat{X}_{-\vq} \hat{X}_{\vq} + \hat{X}_{\vq} \hat{X}_{-\vq}\right) |\Psi_G\rangle =& \sum_{n \not\in \mathcal{G}} \left( \langle \Psi_G | \hat{X}_{-\vq} | n\rangle \langle n | \hat{X}_{\vq} |\Psi_G\rangle + \langle \Psi_G | \hat{X}_{\vq}| n\rangle \langle n | \hat{X}_{-\vq} |\Psi_G\rangle\right) \nonumber\\
    \leq & \sum_{n \not\in \mathcal{G}} \frac{E_n - E_G}{\Delta(\vq)} \left( \langle \Psi_G | \hat{X}_{-\vq} | n\rangle \langle n | \hat{X}_{\vq} |\Psi_G\rangle + \langle \Psi_G | \hat{X}_\vq | n\rangle \langle n | \hat{X}_{-\vq} |\Psi_G\rangle\right) \nonumber\\
    =& \frac{1}{\Delta(\vq)} \langle \Psi_G | \left( \hat{X}_{-\vq} (\hat{H} - E_G) \hat{X}_{\vq} + \hat{X}_{\vq}(\hat{H} - E_G) \hat{X}_{-\vq}\right) |\Psi_G\rangle \nonumber\\
    =& \frac{1}{\Delta(\vq)} \langle \Psi_G | \left( \hat{X}_{-\vq} \hat{H} \hat{X}_{\vq} - \hat{H} \hat{X}_{-\vq} \hat{X}_{\vq} + \hat{X}_{\vq}\hat{H}\hat{X}_{-\vq} - \hat{X}_{\vq}\hat{X}_{-\vq}\hat{H}\right) |\Psi_G\rangle \nonumber \\
    =& \frac{1}{\Delta(\vq)} \langle \Psi_G| [[\hat{X}_{-\vq}, \hat{H}], \hat{X}_{\vq}] |\Psi_G\rangle\,.
\end{align}
By combining the Feynman-Bijl bound with the Bogoliubov's inequality (\ref{eqn:bogoliubov-order-param}), the upper bound for the order parameter can be further transformed into the following form:
\begin{equation}
    |\lambda_\vq|^2 \leq \frac{1}{|\Delta(\vq)|^2} \left(\frac{1}{N_C} \langle \Psi_G | [[\hat{X}_{-\vq}, \hat{H}], \hat{X}_{\vq}] | \Psi_G\rangle\right) \left(\frac{1}{N_C} \langle \Psi_G | [[\hat{\rho}^{(\mu)}_{\vq}, \hat{H}], \hat{\rho}_{-\vq}^{(\mu)}] |\Psi_G \rangle\right)\,.
\end{equation}
An upper bound for the excitation energy $\Delta(\vq)$ can be obtained by reordering the above inequality:
\begin{equation}
    \Delta(\vq) \leq \frac{1}{|\lambda_\vq|} \sqrt{\left(\frac{1}{N_C} \langle \Psi_G | [[\hat{X}_{-\vq}, \hat{H}], \hat{X}_{\vq}] | \Psi_G\rangle\right) \left(\frac{1}{N_C} \langle \Psi_G | [[\hat{\rho}^{(\mu)}_{\vq}, \hat{H}], \hat{\rho}_{-\vq}^{(\mu)}] |\Psi_G \rangle\right)}\,.
\end{equation}
To make this upper bound more concrete, we have to analyze whether the two terms under the square root are bounded from above.
For the first term, the derivation of its upper bound is rather straightforward:
\begin{align}
    \frac{1}{N_C} \langle \Psi_G | [[\hat{X}_{-\vq}, \hat{H}], \hat{X}_{\vq}] | \Psi_G\rangle =& \frac{1}{N_C} \sum_{\vcr, \vcr'} e^{i\vq\cdot (\vcr - \vcr')} \langle \Psi_G | [[\hat{X}_\vcr, \hat{H}], \hat{X}_{\vcr'}] |\Psi_G\rangle \nonumber\\
    =& \sum_{\vcr} e^{i\vq \cdot \vcr} \langle \Psi_G | [[\hat{X}_{\vcr}, \hat{H}], \hat{X}_{\vcr'=\mathbf{0}}] |\Psi_G\rangle\nonumber \\
    \leq & \sum_\vcr \left| \langle \Psi_G | [[\hat{X}_{\vcr}, \hat{H}], \hat{X}_{\vcr'=\mathbf{0}}] |\Psi_G\rangle \right| \nonumber \\
    \leq & || \hat{h}_\vcr ||_S \cdot ||\hat{X}_{\vcr}||^2_S \cdot \mathcal{C}_1\,.
\end{align}
Here the first inequality follows from triangle inequality, and $\mathcal{C}_{1} \geq 1$ is a dimensionless constant that only depends on the locality of operators $\hat{h}_\vcr$ and $\hat{X}_{\vcr=\mathbf{0}}$.
We have also used the translation symmetry of the system to eliminate the factor of $1/N_C$.
For the second term under the square root, note that the charge density operator $\hat{\rho}_\vq$ at $\vq = \mathbf{0}$ reduces to the total charge $\hat{Q}^{(\mu)}$, which naturally commutes with $\hat{H}$, we expect this term to vanish with $\vq \to \mathbf{0}$.
Indeed, if we explicitly evaluate this term, we obtain:
\begin{align}
    \frac{1}{N_C} \langle \Psi_G | [[\hat{\rho}^{(\mu)}_{\vq}, \hat{H}], \hat{\rho}_{-\vq}^{(\mu)}] |\Psi_G \rangle =&  \frac{1}{N_C} \langle \Psi_G | [\vq \cdot\hat{\mathbf{j}}_{\vq}^{(\mu)}, \hat{\rho}_{-\vq}^{(\mu)}] |\Psi_G\rangle \nonumber\\
    =& \frac{1}{N_C} \sum_{\vcr, \bm{\delta}} e^{i\vq \cdot \bm{\delta}} \langle \Psi_G | [\vq \cdot\hat{\mathbf{j}}_{\vcr}^{(\mu)}, \hat{\rho}_{\vcr+ \bm{\delta}}^{(\mu)}] |\Psi_G\rangle \nonumber \\
    =& \sum_{\bm{\delta}} e^{i\vq \cdot \bm{\delta}} \langle \Psi_G | [\vq \cdot \hat{\mathbf{j}}_{\vcr = \mathbf{0}}^{(\mu)}, \hat{\rho}_{\bm{\delta}}] |\Psi_G\rangle\,,
\end{align}
whose upper bound is seemingly proportional to $q$.
In fact, by considering the property we have derived in Eq.~(\ref{eqn:j-Q-commutator}), this upper bound can be further tightened.
Due to the locality of these operators, the commutator between $\hat{\mathbf{j}}_{\vcr}^{(\mu)}$ and $\hat{\rho}_{\vcr+\bm{\delta}}^{(\mu)}$ is only nonzero for small $\bm{\delta}$.
As a consequence, the exponential term in the upper bound can be Taylor expanded, and the whole expression can be written as:
\begin{align}
    \frac{1}{N_C} \langle \Psi_G | [[\hat{\rho}^{(\mu)}_{\vq}, \hat{H}], \hat{\rho}_{-\vq}^{(\mu)}] |\Psi_G \rangle \approx& \sum_{\bm{\delta}} (1 + i\vq\cdot \bm{\delta}) \langle \Psi_G |[ \vq \cdot \hat{\mathbf{j}}^{(\mu)}_{\mathbf{R}=\mathbf{0}}, \hat{\rho}^{(\mu)}_{\bm{\delta}}] | \Psi_G \rangle \nonumber \\
    =& \langle \Psi_G | [\vq\cdot\hat{\mathbf{j}}^{(\mu)}_{\vcr=\mathbf{0}}, \hat{Q}^{(\mu)} ]  | \Psi_G \rangle + i \sum_{\bm{\delta}} \vq \cdot \bm{\delta} \langle \Psi_G | [\vq\cdot\hat{\mathbf{j}}^{(\mu)}_{\vcr=\mathbf{0}}, \hat{\rho}_{\bm{\delta}}^{(\mu)}] | \Psi_G\rangle \nonumber \\
    =&i \sum_{\bm{\delta}} \vq \cdot \bm{\delta} \langle \Psi_G | [\vq\cdot\hat{\mathbf{j}}^{(\mu)}_{\vcr=\mathbf{0}}, \hat{\rho}_{\bm{\delta}}^{(\mu)}] | \Psi_G\rangle \nonumber \\
    \leq& q^2 \cdot \delta_s \cdot || \hat{\mathbf{j}}^{(\mu)}_\vcr ||_S \cdot || \hat{\rho}^{(\mu)}_\vcr ||_S \cdot \mathcal{C}_2\,, \label{eqn:j-rho-upper-bound}
\end{align}
where $\delta_s$ is once again the short distance length scale, and $\mathcal{C}_2$ is another dimensionless constant that depends on the locality of operators $\hat{\mathbf{j}}^{(\mu)}_\vcr$ and $\hat{\rho}_{\vcr}^{(\mu)}$.
With these two upper bounds considered, we can finally conclude the upper bound for the excitation energy $\Delta(\vq)$:
\begin{equation}
    \Delta(\vq) \leq \frac{q}{|\lambda_\vq|} \sqrt{\delta_s\cdot ||\hat{\mathbf{j}}_\vcr^{(\mu)} ||_S \cdot ||\hat{\rho}^{(\mu)}_\vcr ||_S \cdot || \hat{h}_\vcr ||_S \cdot || \hat{X}_{\vcr} ||_S^2} \times \sqrt{\mathcal{C}_1 \mathcal{C}_2}\,.
\end{equation}
Since $\lambda_\vq$ is a continuous function of $\vq$, and in the case with spontaneous symmetry breaking, we have $|\lambda_\vq| > 0$ for small $\vq \neq \mathbf{0}$.
Hence, in the long wavelength limit, we have:
\begin{equation}
    \lim_{\vq \to \mathbf{0}} \Delta(\vq) = 0\,,
\end{equation}
thereby proving the existence of gapless excitations.
Besides, we can also conclude that the dispersion of such gapless excitation in the long wave length limit must satisfy the form of $\Delta(\vq) \propto q^\alpha$ where $\alpha \geq 1$.
The only condition where $\Delta(\vq)$ can remain finite in the $\vq \to \mathbf{0}$ limit is when $\lambda_\vq$ vanishes when $\vq \to \mathbf{0}$, which requires the absence of symmetry breaking.
This completes the proof of the Goldstone's theorem  with translation symmetry preserved.

Before we close this subsection, we note that the Goldstone's theorem is only a constraint on the spectrum in the long wave length limit, and states with larger momenta can be submerged into the continuum spectra at higher energy.
The behavior of these states depend on the detail of the interacting Hamiltonian, and no universal rule applies.

\subsection{Goldstone's theorem with translation symmetry breaking}\label{appsec:translation-symmetry-breaking}
For lattice systems in which translation symmetry do not form a continuous group, the breaking of translation symmetry does not necessarily lead to Goldstone modes.
However, a translation symmetry breaking may also appear together with the breaking of some other local continuous symmetry, which can then lead to Goldstone modes.
A typical example is the antiferromagnetic ordered phase in the square lattice Heisenberg model.
Here, we define and prove the existence of gapless excitations in such case, which is more complicated than the previous case where the translation symmetry is preserved.

Intuitively, translation symmetry breaking will lead to the formation of super-lattice structure.
To characterize the super-lattice structure, we can define the basis vectors of the super-lattice as $\tilde{\mathbf{A}}_1, \tilde{\mathbf{A}}_2, \cdots , \tilde{\mathbf{A}}_d$, which are integer linear combinations of the original lattice vectors.
Accordingly, the reciprocal super-lattice vectors, denoted as $\tilde{\mathbf{B}}_1, \tilde{\mathbf{B}}_2, \cdots, \tilde{\mathbf{B}}_d$, can be defined by the relation $\tilde{\mathbf{A}}_i \cdot \tilde{\mathbf{B}}_j = 2\pi \delta_{ij}$.
A super-cell is then defined as the collection of Bravais lattice vectors that are enclosed by the super-lattice basis vectors:
\begin{equation}
    \textrm{SC} = \left\{ \vlr \Bigg{|} \vlr = \sum_{i=1}^d n_i \mathbf{a}_i,~~~ n_i \in \mathbb{Z},~~~ 0 \leq \vlr \cdot \tilde{\mathbf{B}}_i < 2\pi \right\}\,.
\end{equation}
The total volume of unit cells within a super-cell is given by $V_{SC} = \det(\tilde{\mathbf{A}}_1, \tilde{\mathbf{A}}_2, \cdots, \tilde{\mathbf{A}}_d)$, which is an integer multiple of the original unit cell volume.
Under such super-lattice structure, any Bravais lattice vector $\vcr$ can be represented as $\vcr = \vlr + \sum_i m_i \tilde{\mathbf{A}}_i$, in which $\vlr \in {\rm SC}$ and $m_i \in \mathbb{Z}$.
In the following, we will also denote the lattice vectors corresponding to the super-cells as $\tilde{\vcr} = \sum_i m_i \tilde{\mathbf{A}}_i$.

We then study the general structure of the ground state manifold in the presence of translation symmetry breaking.
In this subsection, we denote a translation symmetry breaking ground state with such real space super-lattice structure as $|\Psi_G\rangle$.
By simply applying a translation operator $\hat{\mathcal{T}}_{\vcr}$ with arbitrary lattice vector $\vcr$, this state will in general be changed to another state, unless $\vcr$ is an integer linear combination of the super-lattice basis vectors $\tilde{\mathbf{A}}_i$:
\begin{equation}
    \hat{\mathcal{T}}_{\tilde{\mathbf{A}}_i}|\Psi_G\rangle = e^{-i\mathbf{K}_G\cdot \tilde{\mathbf{A}}_i} |\Psi_G\rangle\,,
\end{equation}
in which $\mathbf{K}_G$ is a moment defined in the reduced Brillouin zone, spanned by the reciprocal super-lattice vectors $\tilde{\mathbf{B}}_j$.
We can then easily redefine the local terms in the Hamiltonian $\hat{h}_{\vcr}$, as we as the local charge density and current operators in both real space and reciprocal space, according to the super cells.
Therefore, the proof of Goldstone's theorem in the previous subsection can be directly carried over to the super cell case, and the presence of gapless excitations are guaranteed with the corresponding conditions satisfied.

There is one difference between the two cases: the translation operations of the original Bravais lattice still commute with the Hamiltonian, and therefore all the Hamiltonian eigenstates can also be combined into eigenstates of translation operators of the original Bravais lattice vectors.
To demonstrate this, we can construct a set of states that ``recovers'' the translation symmetry of the original Bravais lattice from the translation symmetry breaking state $|\Psi_G\rangle$ as follows:
\begin{align}
    |\Psi_G(\mathbf{K}_G + \tilde{\mathbf{G}})\rangle =& \sum_{\vcr} e^{i(\mathbf{K}_G +\tilde{\mathbf{G}} )\cdot \vcr} \hat{\mathcal{T}}_{\vcr} |\Psi_G\rangle \nonumber\\
    =& \sum_{\tilde{\vcr}} \sum_{\vlr \in {\rm SC}} e^{i(\mathbf{K}_G + \tilde{\mathbf{G}})\cdot (\vlr + \tilde{\vcr})} \hat{\mathcal{T}}_{\vlr+\tilde{\vcr}} |\Psi_G\rangle \nonumber\\
    =& \sum_{\tilde{\vcr}} \sum_{\vlr \in {\rm SC}} e^{i(\mathbf{K}_G + \tilde{\mathbf{G}})\cdot (\vlr + \tilde{\vcr})} e^{-i\mathbf{K}_G \cdot \tilde{\vcr}}\hat{\mathcal{T}}_{\vlr} |\Psi_G\rangle \nonumber \\
    =& N_{SC} \sum_{\vlr\in{\rm SC}} e^{i(\mathbf{K}_G + \tilde{\mathbf{G}})\cdot \vlr} \hat{\mathcal{T}}_{\vlr} |\Psi_G\rangle\,,\label{eqn:translation-symmetry-preserving-ground-state}
\end{align}
where $\tilde{\mathbf{G}}$ is a reciprocal super-lattice vector, and $N_{SC}$ is the number of super-cells in the system.
It is obvious that this state is an eigenstate of a generic translation operator $\hat{\mathcal{T}}_{\vcr}$, whose corresponding momentum is $\mathbf{K}_G + \tilde{\mathbf{G}}$.
As a result, for each translation symmetry breaking state $|\Psi_G\rangle$, we can construct a set of translation symmetry preserving states, whose momentum quantum numbers are differed from each other by reciprocal super-lattice vectors of the translation symmetry breaking super-lattice.
From another perspective, we can also say, that a translation symmetry breaking state $|\Psi_G\rangle$ can be viewed as a coherent superposition of translation symmetry preserving states with different momentum quantum numbers, specifically $\mathbf{K}_G$ and the set of $(\mathbf{K}_G + \tilde{\mathbf{G}})$ for all possible super-cell reciprocal lattice vectors $\tilde{\mathbf{G}}$.
In the mean time, we can also apply the same argument as in the previous subsection, that there will be extra degeneracy associated the spontaneous breaking of the continuous symmetry generated by the $\hat{Q}^{(\mu)}$ operators.
With both factors considered, the spectrum structure of the Hamiltonian can be sketch as shown in Fig.~\ref{fig:spectrum-sketch}(b), in which the momentum is defined according to the original Brillouin zone.

\subsection{Proof of Bogoliubov's inequality}\label{appsec:bogoliubov-inequality}

In this section, we provide the proof of the Bogoliubov's inequality \cite{bogolivbov1970lectures} for the ground state.
To prove this important inequality, we can define the following inner product for any two operators $\hat{A}$ and $\hat{B}$ with a reference ground state wave function $|\Psi_G\rangle$:
\begin{equation}
    (\hat{A}, \hat{B}) = \sum_{n \not \in \mathcal{G}} \frac{\langle \Psi_G | \hat{A}^\dagger| n \rangle \langle n | \hat{B} | \Psi_G\rangle + \langle \Psi_G | \hat{B} | n\rangle \langle n| \hat{A}^\dagger | \Psi_G\rangle}{E_n - E_G}\,.
\end{equation}
This inner product is defined in the {\it linear space of all operators}, and the summation is only over the excited states of the system.
For convenience, we only consider operators $\hat{A}, \hat{B}$, whose matrix elements within the ground state manifold are all zero.
It is obvious to show that this inner product satisfies the following two conditions:
\begin{align}
    & (\hat{A}, \hat{A}) = \sum_{n \not\in \mathcal{G}}\frac{|\langle \Psi_G | \hat{A}^\dagger | n \rangle  |^2 + |\langle n|\hat{A}^\dagger|\Psi_G\rangle|^2}{E_n - E_G} \geq 0\,,\\
    & (\hat{A} + \hat{A}', \hat{B}) = (\hat{A}, \hat{B}) + (\hat{A}', \hat{B})\,,\\
    & (\hat{A}, \hat{B})^* = (\hat{B}, \hat{A})\,.
\end{align}
Equipped by these properties, one can apply the Cauchy-Schwarz inequality to this inner product, which gives:
\begin{equation}
    |(\hat{A}, \hat{B})|^2 \leq (\hat{A}, \hat{A})(\hat{B}, \hat{B})\,.
\end{equation}
Note that the norm of an operator $\hat{A}$ under this inner product is actually upper bounded by the gap:
\begin{equation}
    (\hat{A}, \hat{A}) = \sum_{n \not\in \mathcal{G}} \frac{|\langle \Psi_G | \hat{A}^\dagger | n \rangle  |^2 + |\langle n|\hat{A}^\dagger|\Psi_G\rangle|^2}{E_n - E_G} \leq \frac{1}{\Delta_g} \langle \Psi_G | \left(\hat{A}^\dagger \hat{A} + \hat{A}\hat{A}^\dagger\right) |\Psi_G\rangle\,,~~~\Delta_g = \min_{n \not\in \mathcal{G}} (E_n - E_G)\,.
\end{equation}
Using this result, we can then conclude that for any two operators $\hat{A}$ and $\hat{B}$, we have:
\begin{equation}
    |(\hat{A}, \hat{B})|^2 \leq \frac{1}{\Delta_g} \langle \Psi_G | \left(\hat{A}^\dagger \hat{A} + \hat{A}\hat{A}^\dagger\right) |\Psi_G\rangle \cdot (\hat{B}, \hat{B})\,.
\end{equation}

The Bogoliubov's inequality can therefore be derived by considering the special case where $\hat{B} = [\hat{C}, \hat{H}]$ for some operator $\hat{C}$.
In particular, when $\langle \Psi_G | \hat{A} | \Psi_G\rangle = 0$ and $\langle \Psi_G | \hat{C} | \Psi_G\rangle = 0$, the norm of $[\hat{C}, \hat{H}]$, as well as the inner products between $\hat{A}$ and $[\hat{C}, \hat{H}]$, can be expressed as:
\begin{align}
    ([\hat{C}, \hat{H}], [\hat{C}, \hat{H}]) =& \sum_{n \not\in \mathcal{G}} \frac{|\langle \Psi_G | [\hat{C}, \hat{H}]^\dagger | n\rangle|^2 + |\langle n | [\hat{C}, \hat{H}]^\dagger | \Psi_G\rangle|^2}{E_n - E_G} \nonumber\\
    =& \sum_{n \not\in \mathcal{G}} \frac{ (E_G - E_n)\langle \Psi_G | \hat{C}^\dagger | n\rangle \langle n | [\hat{C}, \hat{H}] | \Psi_G\rangle + (E_n - E_G) \langle \Psi_G | [\hat{C}, \hat{H}]  | n \rangle \langle n | \hat{C}^\dagger |\Psi_G \rangle }{E_n - E_G} \nonumber\\
    =& \langle \Psi_G | [[\hat{C}, \hat{H}] , \hat{C}^\dagger] | \Psi_G\rangle \,.\\
    (\hat{A}, [\hat{C}, \hat{H}]) =& \sum_{n \not\in \mathcal{G}} \frac{\langle \Psi_G | \hat{A}^\dagger | n\rangle \langle n | [\hat{C}, \hat{H}] | \Psi_G\rangle + \langle \Psi_G | [\hat{C}, \hat{H}] | n\rangle \langle n | \hat{A}^\dagger | \Psi_G\rangle}{E_n - E_G} \nonumber\\
    =& \sum_{n \not\in \mathcal{G}} \frac{(E_G - E_n) \langle \Psi_G | \hat{A}^\dagger | n\rangle \langle n | \hat{C} | \Psi_G\rangle + (E_n - E_G) \langle \Psi_G | \hat{C} | n\rangle \langle n | \hat{A}^\dagger | \Psi_G\rangle}{E_n - E_G} \nonumber\\
    =& \langle \Psi_G | [\hat{C},\hat{A}^\dagger] |\Psi_G\rangle\,.
\end{align}
By combining the above two equations with the Cauchy-Schwarz inequality, we conclude that:
\begin{equation}\label{eqn:bogoliubov-inequality-1}
    \boxed{\left|\langle \Psi_G|[\hat{C}, \hat{A}^\dagger]|\Psi_G \rangle\right|^2 \leq \frac{1}{\Delta_g} \langle \Psi_G | \left(\hat{A}^\dagger \hat{A} + \hat{A}\hat{A}^\dagger\right) |\Psi_G\rangle \langle \Psi_G | [[\hat{C}, \hat{H}], \hat{C}^\dagger] |\Psi_G\rangle\,.}
\end{equation}
This is the celebrated {\it Bogoliubov's inequality} for ground state, which is valid for any choice of the operators $\hat{A}$ and $\hat{C}$, whose matrix elements within the ground state manifold are all zero.

\section{Multi-partite entanglement witness in symmetry broken phases}\label{appsec:ssb-qfi}

\subsection{Multi-partite entanglement witness from quantum Fisher information}

One of the most astonishing prediction of quantum mechanics is the violation of Bell's inequality \cite{Bell1964Einstein}.
The key idea behind the Bell's inequality is that, for a bipartite {\it classical} system, certain correlation functions between the two parts of the system can never get greater than certain thresholds.
On the other hand, if two {\it quantum} systems are entangled together, the corresponding correlation functions can exceed these classical thresholds.
Such {\it entanglement witness} can be generalized to multi-partite systems via the concept of quantum Fisher information (QFI) \cite{Hyllus2012Fisher, Toth2012Multipartite}.
For a pure state $|\varphi\rangle$, one widely used definition of QFI is:
\begin{equation}
    F_Q\left(\varphi, \hat{O}_\vq\right) = 4 \left(\langle \varphi | \hat{O}_{-\vq} \hat{O}_{\vq} | \varphi \rangle - \left| \langle \varphi| \hat{O}_\vq |\varphi \rangle\right|^2\right)\,.
\end{equation}
Here $\hat{O}_\vq$ is an operator with the form of:
\begin{equation}
    \hat{O}_{\vq} = \sum_{\vcr} \hat{O}_{\vcr} e^{-i\vq\cdot \vcr}\,,
\end{equation}
where $\hat{O}_\vcr$ is a local Hermitian operator acting {\it within a single cell} labeled by $\vcr$.
In the following, we will show how the value of $F_Q(\varphi, \hat{O}_{\vq})$ is upper bounded by the ``separability'' of $|\varphi\rangle$.
Let us first assume the state $|\varphi\rangle$ is a separable quantum state defined on a lattice system that can be partitioned into $k$ patches $\{X_j|j=1,2,\cdots,k\}$, and the state $|\varphi\rangle$ is only entangled within each patch, while there is no entanglement between different patches.
Hence, the state $|\varphi\rangle$ can be written as the following direct product form:
\begin{equation}
    |\varphi\rangle = \bigotimes_{j=1}^k |\varphi_j\rangle\,.
\end{equation}
Under such assumption, QFI can be decomposed into a simple summation form as follows:
\begin{align}
    F_Q\left(\varphi, \hat{O}_\vq\right) =& 4 \left( \sum_{j, j'} \langle \varphi| \hat{O}_{X_j}^\dagger \hat{O}_{X_j'} |\varphi \rangle - \left| \langle \varphi| \sum_j \hat{O}_{X_j} |\varphi \rangle \right|^2 \right) \nonumber \\
    =& 4 \left( \sum_{j} \langle \varphi_j| \hat{O}_{X_j}^\dagger \hat{O}_{X_j} |\varphi_j \rangle + \sum_{j \neq j'} \langle \varphi_j | \hat{O}_{X_j}^\dagger |\varphi_j \rangle \langle \varphi_{j'}| \hat{O}_{X_{j'}} | \varphi_{j'}\rangle - \sum_{j, j'} \langle \varphi_j| \hat{O}^\dagger_{X_j} |\varphi_j \rangle \langle \varphi_{j'}| \hat{O}_{X_{j'}} |\varphi_{j'} \rangle \right) \nonumber\\
    =& 4 \sum_j \left( \langle \varphi_j| \hat{O}^\dagger_{X_j} \hat{O}_{X_j} | \varphi_j\rangle - \left|\langle \varphi_j | \hat{O}_{X_j} |\varphi_j\rangle \right|^2 \right)\,,
\end{align}
where we have used the shorthand notation for the operators $\hat{O}_{X_j}$ that only act within the patch $X_j$:
\begin{equation}
    \hat{O}_{X_j} = \sum_{\vcr \in X_j} \hat{O}_\vcr e^{-i\vq\cdot \vcr}\,.
\end{equation}
We can then consider each individual patch separately.
Within $j$-th patch, the ``variance'' of operator $\hat{O}_{X_j}$ has been proved \cite{Wang2025Local} to be bounded by:
\begin{equation}
    \langle \varphi_j| \hat{O}^\dagger_{X_j} \hat{O}_{X_j} | \varphi_j\rangle - \left|\langle \varphi_j | \hat{O}_{X_j} |\varphi_j\rangle \right|^2 \leq (h_{\rm max} - h_{\rm min})^2 \frac{s_j^2}{4}\,,
\end{equation}
by utilizing the hermiticity and locality of the operator $\hat{O}_{\vcr}$.
Here $h_{\rm max}, h_{\rm min}$ stand for the maximum and minimum eigenvalues of the operator $\hat{O}_{\vcr}$, and $s_j$ stands for the size of the patch $X_j$, which is defined as the number of unit cells enclosed by $X_j$.
Thus, under such separable assumption, the QFI is upper bounded by the following expression:
\begin{equation}\label{eqn:qfi-upper-bound-1}
    F_Q\left(\varphi, \hat{O}_\vq\right) \leq \left(h_{\rm max} - h_{\rm min} \right)^2 \sum_{j=1}^{k} s_j^2\,.
\end{equation}

Now, we assume the largest mutually disentangled patch size is $m = \max_j s_j$.
In such case, we have $\sum_{j=1}^k s_j = N_C$ and $1 \leq s_j \leq m$.
To maximize the right-hand side of (\ref{eqn:qfi-upper-bound-1}), one can consider the case where there are $\lfloor\frac{N_C}{m} \rfloor$ patches with size $m$, and one patch with size $r = N_C \mod m < m$.
One can therefore obtain an upper bound for the QFI:
\begin{equation}
    F_Q\left(\varphi, \hat{O}_\vq\right) \leq \left( h_{\rm max} - h_{\rm min} \right)^2 \left( m^2\lfloor \frac{N_C}{m}\rfloor + r^2\right) \leq \left( h_{\rm max} - h_{\rm min} \right)^2 \left( m^2\lfloor \frac{N_C}{m}\rfloor + rm\right) = \left( h_{\rm max} - h_{\rm min} \right)^2 m N_C\,.
\end{equation}
We can then normalize the QFI accordingly, which will be directly upper bounded by the entanglement depth $m$:
\begin{equation}
    {\rm nQFI}\left(\varphi, \hat{O}_\vq\right) \equiv \frac{F_Q\left(\varphi, \hat{O}_\vq\right)}{N_C\left( h_{\rm max} - h_{\rm min} \right)^2} \leq m\,.
\end{equation}
In other words, the value of nQFI can be considered as a lower bound on the entanglement depth.
For example, if nQFI for an operator $\hat{O}_{\vq}$ is greater than integer $m$, then the entanglement depth is at least $(m+1)$, implying this state has {\it at least} one patch contains {\it at least} $(m+1)$ mutually entangled cells.

\subsection{Experimental measurement of QFI}

Another reason why QFI is appealing is its experimental measurability.
At zero temperature, the quantum state is frozen in the ground state $\Psi_G$, and its corresponding QFI is simply an integration of the imaginary part of the dynamical susceptibility:
\begin{align}
    & F_Q\left(\Psi_G, \hat{O}_\vq\right) = \frac{4}{\pi} \int_0^{+\infty}d \omega \, {\rm Im}\,\chi_{\hat{O}_\vq}(\omega)\,,\\
    & \chi_{\hat{O}_\vq}(\omega) = -i \int_{0}^{+\infty} dt\, e^{i\omega t}\langle \Psi_G | \left[\hat{O}_{-\vq}(t), \hat{O}_{\vq}\right] |\Psi_G\rangle\,,
\end{align}
where $\hat{O}_{-\vq}(t) = e^{-i\hat{H}t} \hat{O}_{-\vq} e^{i\hat{H}t}$ is the time-dependent operator in the Heisenberg picture.
The dynamical susceptibility $\chi_{\hat{O}_\vq}(\omega)$ for certain operators, such as local spin or charge operators, can be obtained from inelastic X-ray scattering (IXS) or optical conductivity experiments, respectively.
Thus, it is widely considered that QFI is valuable in quantifying entanglement in the experimental quantum material science.

\subsection{Proof of QFI lower bound}

In this subsection, we study the quantum Fisher information in spontaneous symmetry breaking phases.
In particular, we consider a ground state with spontaneous continuous symmetry breaking.
Notice that, in one of the forms of the Bogoliubov's inequality (\ref{eqn:bogoliubov-inequality-1}), the ground state correlation function with a similar form to QFI appears on the right-hand side.
It is natural to expect this inequality could unveil some relationship between the excitation spectrum and the QFI.
By applying this form of the Bogoliubov's inequality to the definition of the twisted order parameter defined in Eq.~(\ref{eqn:twisted-order-parameter}), we obtain:
\begin{equation}
    |\lambda_\vq|^2\leq \frac{1}{\Delta(\vq)} \left(\frac{1}{N_C}\langle \Psi_G | \left(\hat{X}_{\vq} \hat{X}_{-\vq} + \hat{X}_{-\vq} \hat{X}_{\vq}\right) | \Psi_G\rangle \right) \left( \frac{1}{N_C} \langle \Psi_G | [[\hat{\rho}_{\vq}^{(\mu)}, \hat{H}], \hat{\rho}_{-\vq}^{(\mu)}] |\Psi_G\rangle\right)\,.
\end{equation}
This inequality leads to a {\it lower bound} for the ground state correlation function:
\begin{equation}\label{eqn:X-correlator-lower-bound}
    \langle \Psi_G | \left(\hat{X}_{\vq} \hat{X}_{-\vq} + \hat{X}_{-\vq} \hat{X}_{\vq}\right) | \Psi_G\rangle \geq \frac{N_C \Delta(\vq) |\lambda_\vq|^2}{\frac{1}{N_C} \langle \Psi_G |[[\hat{\rho}^{(\mu)}_\vq, \hat{H}], \hat{\rho}^{(\mu)}_{-\vq}] | \Psi_G\rangle } \geq \frac{N_C}{\delta_s\cdot || \hat{\mathbf{j}}^{(\mu)}_\vcr ||_S \cdot || \hat{\rho}^{(\mu)}_\vcr ||_S \cdot \mathcal{C}_2} \cdot \frac{\Delta(\vq) |\lambda_\vq|^2}{q^2}\,.
\end{equation}
Here we have applied the inequality (\ref{eqn:j-rho-upper-bound}) to the denominator.
When the ground state $|\Psi_G\rangle$ is translation invariant, the expectation value of $\hat{X}_{\vq}$ is equal zero for any $\vq \neq \mathbf{0}$.
Additionally, as $\hat{X}_{\vcr}$ are local operators that are strictly defined within each unit cell, the $\hat{X}_{\vq}$ and $\hat{X}_{-\vq}$ will commute with each other.
With these factors considered, the above correlation function of $\hat{X}_{\pm\vq}$ is related to the QFI through:
\begin{equation}
    \langle\Psi_G |\left( \hat{X}_\vq \hat{X}_{-\vq} + \hat{X}_{-\vq} \hat{X}_{\vq} \right) |\Psi_G \rangle = \frac12 F_Q\left( \Psi_G, \hat{X}_{\vq}\right)\,.
\end{equation}
As such, inequality (\ref{eqn:X-correlator-lower-bound}) is a lower bound for the QFI as well:
\begin{equation}
    F_Q\left(\Psi_G, \hat{X}_{\vq}\right) \geq \frac{2 N_C}{\delta_s \cdot || \hat{\mathbf{j}}^{(\mu)}_\vcr ||_S \cdot || \hat{\rho}_{\vcr}^{(\mu)} ||_S \cdot \mathcal{C}_2} \cdot \frac{\Delta(\vq) |\lambda_\vq|^2 }{q^2}\,.
\end{equation}
The corresponding lower bound for the normalized QFI is therefore given by:
\begin{align}
    & {\rm nQFI}\left(\Psi_G, \hat{X}_{\vq}\right) \geq \mathcal{K} \cdot \frac{\Delta(\vq) | \lambda_\vq |^2}{q^2 }\,.\label{eqn:ssb-qfi-lower-bound} \\
    & \mathcal{K} = \frac{2}{(h_{\rm max} - h_{\rm min})^2\cdot \delta_s\cdot || \hat{\mathbf{j}}^{(\mu)}_\vcr ||_S \cdot || \hat{\rho}_{\vcr}^{(\mu)} ||_S \cdot \mathcal{C}_2}\,.
\end{align}
Here we introduce $\mathcal{K}$ as a constant coefficient for notation convenience, which does {\it not} depend on the system size.

Now we assume the low energy excitation has the form of $\Delta(\vq) \propto q^\alpha$.
With this considered, the nQFI at small wave vectors $\vq$ can be lower bounded by:
\begin{equation}\label{eqn:ssb-qfi-approx-lower-bound}
    {\rm nQFI}\left(\Psi_G, \hat{X}_{\vq}\right) \geq \mathcal{O} \left( \lambda_\mathbf{0}^2 q^{\alpha-2} \right)\,,~~\text{when}~\vq \to \mathbf{0}\,.
\end{equation}
Hence, if the low energy excitation dispersion is ``faster'' than a quadratic function in a continuous symmetry broken phase, the nQFI will diverge as $\vq \to \mathbf{0}$, thereby witness a large entanglement depth.
We note that, the large nQFI is neither associated to the charge of the broken symmetry generator $\hat{\rho}^{(\mu)}_\vq$, nor the operator associated with the order parameter.
Instead, if one can find the operator $\hat{X}$, whose commutator with the broken symmetry generator is proportional to the order parameter, then its nQFI may diverge as $\vq \to \mathbf{0}$.

This upper bound provides important insights into understanding the behavior of QFI in various quantum many-body systems with or without continuous symmetry breaking:
\begin{itemize}
    \item Ref.~\cite{Wang2025Local} have proved that the nQFI associated with local fermion bilinear operators in noninteracting Fermi gases are always upper bounded by unity;
    random phase approximation calculation have also shown that in weakly interacting Fermi liquid states, the nQFI associated with these local fermion bilinear operators will be enhanced from their noninteracting values, while they are still not able to witness a large entanglement depth.
    Indeed, there is no symmetry breaking in Fermi liquid states, therefore $\lambda_\mathbf{0} = 0$; additionally, the particle-hole continuum at finite wave vector $q < 2k_F$ usually extends to zero energy [see Fig.~\ref{fig:spectrum-sketch}(c)], leading to a vanishing $\Delta(\vq)$.
    Hence, the lower-bound in (\ref{eqn:ssb-qfi-approx-lower-bound}) reduces to zero, and we are not able to ensure large entanglement witnessed by nQFI of local fermion bilinear operators.

    \item In most ordered phases with continuous symmetry breaking, the Goldstone modes disperse linearly with wave vector $\vq$, for example, the magnon in antiferromagnetic states or phonon in superfluid states.
    In such case, we are always able to find a proper operator $\hat{X}_\vq$ whose nQFI diverges as $q^{-1}$ when $\vq \to 0$, therefore able to witness a large entanglement depth.

    \item The ground state of ferromagnetic Heisenberg model is a special example with spontaneous $SU(2)$ symmetry breaking.
    $|\Psi_G\rangle = |\uparrow \uparrow \cdots \uparrow \rangle$ is a product state with no quantum entanglement, while at the same time an exact eigenstate of the Hamiltonian.
    Since its entanglement depth is $m = 1$, we easily conclude that the ground state nQFI for any operator will be upper bounded by $1$. To avoid divergence of (\ref{eqn:ssb-qfi-approx-lower-bound}), the exponent of Goldstone mode dispersion must satisfy $\alpha \geq 2$.
    Indeed, the magnon bands in ferromagnetic Heisenberg model in long wave length limit are quadratic, i.e., $\alpha = 2$, which does not contradict with what we expect from the lower bound of nQFI.
    In addition to ferromagnetic Heisenberg model, several other frustration free models with spontaneous symmetry breaking \cite{Watanabe2024Critical} can have $\alpha \geq 2$ Goldstone mode dispersion.
    The comb lattice model we presented in the main text also has modes with $\Delta(q) \sim q^2$, which is {\it not} frustration free \cite{Wang2026Spontaneous}.
    The nQFI of the $\hat{X}_\vq$ operators in these systems are {\it not} guaranteed to diverge in the thermodynamic limit.

    \item As we have argued in Sec.~\ref{appsec:goldstone-proof}, the presence of gapless Goldstone modes in spontaneous symmetry breaking states require several unobvious conditions.
    For example, the Hamiltonian has to be local in real space, and the broken symmetry generators have to commute with translation operators.
    When these conditions are not satisfied, it is no longer guaranteed that we can find a proper operator $\hat{X}_\vq$ whose nQFI witnesses a large entanglement depth even if there is a continuous symmetry breaking.

\end{itemize}

\section{Linear spin wave analysis}\label{appsec:linear-spin-wave}

Linear spin wave theory based on the large-$S$ approximation of the Holstein-Primakoff transformation \cite{Holstein1940Field} is a powerful tool for understanding the magnon spectrum in magnetically ordered systems.
In this section, we derive the magnon dispersion of the two models introduced in the main text.

\subsection{Comb lattice model}

Due to its bipartite geometric structure, the classical ground state of the antiferromagnetic Heisenberg model on comb lattice is obviously given by:
\begin{equation}\label{eqn:comb-vacuum-state}
    |\Phi_0\rangle = \bigotimes_{j=1}^L |\downarrow_{j,A} \uparrow_{j,B} \uparrow_{j,C}\rangle\,,
\end{equation}
in which $\uparrow$ and $\downarrow$ stand for the most polarized states along positive and negative $z$ directions, respectively.
The quantum correction to this classical ground state can be treated by the celebrated Holstein-Primakoff transformation with large-$S$ approximation:
\begin{align}
    & \hat{S}_{j,A}^+ \approx \sqrt{2S} \hat{a}_j^\dagger\,,~~\hat{S}_{j,A}^- \approx \sqrt{2S}\hat{a}_j\,,~~\hat{S}_{j,A}^z = \hat{a}^\dagger_j \hat{a}_j - S\,,\\
    & \hat{S}_{j,B}^+ \approx \sqrt{2S}\hat{b}_j\,,~~\hat{S}_{j,B}^- \approx \sqrt{2S}\hat{b}_j^\dagger\,,~~\hat{S}_{j,B}^z = S- \hat{b}^\dagger_j \hat{b}_j \,,\\
    & \hat{S}_{j,C}^+ \approx\sqrt{2S} \hat{c}_j\,,~~\hat{S}_{j,C}^- \approx \sqrt{2S}\hat{c}_j^\dagger\,,~~\hat{S}_{j,C}^z = S - \hat{c}^\dagger_j \hat{c}_j \,,
\end{align}
where $S$ is the angular quantum number of spins in the model, and $\hat{a}^\dagger, \hat{a}$, $\hat{b}^\dagger, \hat{b}$, and $\hat{c}^\dagger, \hat{c}$ are the creation/annihilation operators of the $A$, $B$, and $C$ sublattices, which satisfy the canonical bosonic commutation relations.
With Eq.~(\ref{eqn:comb-vacuum-state}) chosen as the vacuum of these boson operators, such transformation correctly captures the algebra of spin operators when $S \gg 1$.

By applying the aforementioned approximations, the Heisenberg Hamiltonian can be written as the following quadratic form of bosonic opertors:
\begin{align}
    \hat{H} =& J \sum_{j = 1}^{L} \left(\hat{\mathbf{S}}_{j,A} \cdot \hat{\mathbf{S}}_{j,B} + \hat{\mathbf{S}}_{j,A} \cdot \hat{\mathbf{S}}_{j,C} + \hat{\mathbf{S}}_{j,B} \cdot \hat{\mathbf{S}}_{j+1,A}\right) \nonumber \\
     =& J \sum_{j = 1}^{L} \left(\frac12 \hat{S}^+_{j,A} \hat{S}^-_{j,B} + \frac12 \hat{S}^-_{j,A} \hat{S}^+_{j,B} + \hat{S}^z_{j,A} \hat{S}^z_{j,B} + \frac12 \hat{S}^+_{j,A} \hat{S}^-_{j,C} + \frac12 \hat{S}^-_{j,A} \hat{S}^+_{j,C} + \hat{S}^z_{j,A} \hat{S}^z_{j,C} \right. \nonumber \\
     & \left. + \frac12 \hat{S}^+_{j,B} \hat{S}^-_{j+1,A} + \frac12 \hat{S}^-_{j,B} \hat{S}^+_{j+1,A} + \hat{S}^z_{j,B} \hat{S}^z_{j+1,A} \right) \nonumber \\
     \approx & J \sum_{j = 1}^L\left[\left(S \hat{a}_j^\dagger \hat{b}_j^\dagger + S \hat{a}^\dagger_j \hat{c}^\dagger_j + S \hat{b}^\dagger_{j} \hat{a}^\dagger_{j+1} + {\rm h.c.}\right) + \left( \hat{a}^\dagger_j \hat{a}_j - S \right)\left( S - \hat{b}^\dagger_j \hat{b}_j\right) + \left( \hat{a}^\dagger_j \hat{a}_j - S \right)\left( S - \hat{c}^\dagger_j \hat{c}_j\right) \right. \nonumber \\
     & \left. + \left( S - \hat{b}^\dagger_j \hat{b}_j\right)\left( \hat{a}^\dagger_{j+1} \hat{a}_{j+1} - S \right) \right] \nonumber \\
     \approx & JS \sum_{j = 1}^L\left[\left(\hat{a}_j^\dagger \hat{b}_j^\dagger + \hat{a}^\dagger_j \hat{c}^\dagger_j + \hat{b}^\dagger_{j} \hat{a}^\dagger_{j+1} + {\rm h.c.}\right) + 3 \hat{a}^\dagger_j \hat{a}_j + 2\hat{b}^\dagger_j \hat{b}_j + \hat{c}^\dagger_j \hat{c}_j \right] + {\rm const.}\,,
\end{align}
in which the 4-boson interaction terms are neglected due to the large-$S$ approximation.
Then, using the translation symmetry of the system, we define the Fourier transformation of these bosonic operators as:
\begin{equation}
    \hat{a}_q^\dagger = \frac{1}{\sqrt{L}} \sum_{j = 1}^L e^{iq R_j} \hat{a}^\dagger_j\,,~~~\hat{b}_q^\dagger = \frac{1}{\sqrt{L}} \sum_{j = 1}^L e^{iq R_j} \hat{b}^\dagger_j\,,~~~\hat{c}_q^\dagger = \frac{1}{\sqrt{L}} \sum_{j = 1}^L e^{iq R_j} \hat{c}^\dagger_j\,.
\end{equation}
The linear spin wave Hamiltonian can accordingly be reorganized as the following simple form:
\begin{equation}
    \hat{H}_{\rm LSW} = JS \sum_q \left[ \left( \hat{a}^\dagger_q \hat{b}^\dagger_{-q} + \hat{a}^\dagger_q \hat{c}^\dagger_{-q} + \hat{b}^\dagger_q \hat{a}^\dagger_{-q} e^{iq} +{\rm h.c.}\right) + 3 \hat{a}^\dagger_q \hat{a}_q + 2 \hat{b}^\dagger_q \hat{b}_q + \hat{c}^\dagger_q \hat{c}_q\right] = \frac12 \sum_q \hat{\Psi}_q^\dagger \mathcal{H}_{\rm B}(q) \hat{\Psi}_q + {\rm const}.\,,
\end{equation}
where the bosonic Nambu spinor has the form of:
\begin{equation}
    \hat{\Psi}_q = \left(\hat{a}_q , \hat{b}_q , \hat{c}_q , \hat{a}^\dagger_{-q} , \hat{b}^\dagger_{-q} , \hat{c}^\dagger_{-q} \right)^T\,,
\end{equation}
and the Bogoliubov matrix is:
\begin{equation}
    \mathcal{H}_{\rm B}(q) = JS \left(\begin{matrix}
        3 & 0 & 0 & 0 & (1 + e^{-iq}) & 1 \\
        0 & 2 & 0  & (1 + e^{iq}) & 0 & 0 \\
        0 & 0 & 1 & 1 & 0 & 0\\
        0 & (1 + e^{-iq}) & 1 & 3 & 0 & 0 \\
        (1 + e^{iq}) & 0 & 0 & 0 & 2 & 0 \\
        1 & 0 & 0 & 0 & 0 & 1
    \end{matrix}\right)\,.
\end{equation}

This Hamiltonian can be solved by rotating the bosonic operators into a new basis, under which the quadractic form becomes diagonal.
Such transformation is known as Bogoliubov transformation, and has been systematically reviewed in Ref.~\cite{ripka1986quantum}.
To perform such transformation, we start with analyzing the general structure of the matrix $\mathcal{H}_{\rm B}(q)$.
Due to the canonical commutation relation of the bosonic operators, this matrix will always have the following form:
\begin{equation}
    \mathcal{H}_{\rm B}(q) = \left(
        \begin{matrix}
            h_q & D_q \\
            D_q^\dagger & h_{-q}^T
        \end{matrix}
    \right)\,,
\end{equation}
where the diagonal block $h_q$ is Hermitian, and the off-diagonal block $D_{q}$ satisfies $D_q = D_{-q}^T$.
In the case of comb lattice model, these two matrices are:
\begin{equation}
    h_q = JS\left(
        \begin{matrix}
            3 & 0 & 0 \\
            0 & 2 & 0 \\
            0 & 0 & 1
        \end{matrix}
    \right)\,,~~~D_q = JS\left(
        \begin{matrix}
            0 & (1 + e^{-iq}) & 1 \\
            (1 + e^{iq}) & 0 & 0 \\
            1 & 0 & 0
        \end{matrix}
    \right)\,.
\end{equation}
We then denote the matrix connecting the original bosonic operators $\hat{\Psi}_q$ and the new bosonic operators $\hat{\Phi}_q$ as $W_q$, and they are related with each other via:
\begin{equation}
    \hat{\Phi}_q = W_q \hat{\Psi}_q\,.
\end{equation}
In the case of the comb lattice Heisenberg model, the matrix $W_q$ is $6\times 6$.
In order to ensure the new operators $\hat{\Phi}_q$ are still canonical bosonic operators, the matrix $W_q$ also has to satisfy the following condition:
\begin{equation}
    W_q \eta W_q^\dagger = \eta\,,~~~\eta = \left(
        \begin{matrix}
            \mathbb{1} & \mathbb{0} \\
            \mathbb{0} & -\mathbb{1}
        \end{matrix}
    \right)\,,
\end{equation}
meaning that $W_q$ is not a unitary matrix.
This {\it disallows} us to use the usual {\it Schur decomposition} to diagonalize the Hermitian matrix $\mathcal{H}_{\rm B}(q)$.
Instead, we have to consider the following non-Hermitian matrix:
\begin{equation}\label{eqn:non-hermitian-bdg-ham}
    \tilde{\mathcal{H}}_{\rm B}(q) = \eta \mathcal{H}_{\rm B}(q) = \left(
        \begin{matrix}
            h_q & D_q \\
            -D_q^\dagger & -h_{-q}^T
        \end{matrix}
    \right)\,,
\end{equation}
It has been shown that, if $\mathcal{H}_{\rm B}(q)$ is {\it semi-positive definite}, the eigenvalues of $\eta \mathcal{H}_{\rm B}(q)$ will always be real, and one can always find a matrix $W_q$ that ensures the matrix $W^{-1\dagger}_q \mathcal{H}_{\rm B}(q) W^{-1}_q$ being {\it diagonal}, with its diagonal elements the same as the {\it positive eigenvalues} of $\eta\mathcal{H}_{\rm B}(q)$ \cite{ripka1986quantum}.
By doing so, the spectrum of the spin Hamiltonian can be obtained.
The dispersion shown in Fig.~\ref{fig:models}(c) is solved by directly solving the eigenvalues of Eq.~(\ref{eqn:non-hermitian-bdg-ham}).

\subsection{Square lattice model}

The calculation of the magnon in the antiferromagnetic phase of Heisenberg model on square lattice is similar to the comb lattice example we considered in the previous subsection.
The classical ground state of this model is given by the following N\'eel order wave function:
\begin{equation}
    |\Phi_0\rangle = \bigotimes_{\tilde{\vcr}} |\downarrow_{\tilde{\vcr}, A} \uparrow_{\tilde{\vcr}, B} \rangle\,,
\end{equation}
where the two sublattices in each cell $\tilde{\vcr}$ are occupied by opposite spin particles.
Using this N\'eel state as the vacuum reference state of the large-$S$ Holstein-Primakov transformation, the Heisenberg Hamiltonian becomes the following form:
\begin{align}
    \hat{H} =& J \sum_{\tilde{\vcr}} \left(\hat{\mathbf{S}}_{\tilde{\vcr}, B} \cdot \hat{\mathbf{S}}_{\tilde{\vcr}, A} + \hat{\mathbf{S}}_{\tilde{\vcr}, B} \cdot \hat{\mathbf{S}}_{\tilde{\vcr} + \tilde{\mathbf{A}}_1, A} + \hat{\mathbf{S}}_{\tilde{\vcr}, B} \cdot \hat{\mathbf{S}}_{\tilde{\vcr} + \tilde{\mathbf{A}}_2, A} + \hat{\mathbf{S}}_{\tilde{\vcr}, B} \cdot \hat{\mathbf{S}}_{\tilde{\vcr}+ \tilde{\mathbf{A}}_1 + \tilde{\mathbf{A}}_2, A}  \right)\\
    \approx & JS \sum_{\tilde{\vcr}} \left[\left(\hat{b}^\dagger_{\tilde{\vcr}} \hat{a}^\dagger_{\tilde{\vcr}} + \hat{b}^\dagger_{\tilde{\vcr}} \hat{a}^\dagger_{\tilde{\vcr} + \tilde{\mathbf{A}}_1} + \hat{b}^\dagger_{\tilde{\vcr}} \hat{a}^\dagger_{\tilde{\vcr} + \tilde{\mathbf{A}}_2} + \hat{b}^\dagger_{\tilde{\vcr}} \hat{a}^\dagger_{\tilde{\vcr} + \tilde{\mathbf{A}}_1 + \tilde{\mathbf{A}}_2} + {\rm h.c.}\right) + 4 \hat{a}^\dagger_{\tilde{\vcr}} \hat{a}_{\tilde{\vcr}} + 4 \hat{b}^\dagger_{\tilde{\vcr}} \hat{b}_{\tilde{\vcr}}\right] \nonumber \\
    =& JS \sum_{\vq} \left[\left(\hat{b}^\dagger_\vq \hat{a}^\dagger_{-\vq} + \hat{b}^\dagger_\vq \hat{a}^\dagger_{-\vq}e^{i\vq\cdot \tilde{\mathbf{A}}_1} + \hat{b}^\dagger_\vq \hat{a}^\dagger_{-\vq}e^{i\vq\cdot \tilde{\mathbf{A}}_2} + \hat{b}^\dagger_\vq \hat{a}^\dagger_{-\vq}e^{i\vq\cdot (\tilde{\mathbf{A}}_1 + \tilde{\mathbf{A}}_2)} + {\rm h.c.}\right) + 4 \hat{a}^\dagger_\vq \hat{a}_\vq + 4 \hat{b}^\dagger_{\vq} \hat{b}_\vq\right]\,.
\end{align}
Using a Nambu spinor defined as $\hat{\Psi}_\vq = \left(\hat{a}_\vq, \hat{b}_\vq ,\hat{a}_{-\vq}^\dagger, \hat{b}_{-\vq}^\dagger\right)^T$, one can obtain the corresponding Bogoliubov matrix as follows:
\begin{equation}\label{eqn:bogoliubov-square}
    \mathcal{H}_{\rm B}(\vq) = JS\left(\begin{matrix}
        4 & 0 & 0 & \lambda_{-\vq}  \\
        0 & 4 & \lambda_\vq & 0 \\
        0 & \lambda^*_\vq & 4 & 0 \\
        \lambda^*_{-\vq} & 0 & 0 & 4
    \end{matrix}\right)\,,~~~\lambda_\vq = 1 + e^{i\vq \cdot \tilde{\mathbf{A}}_1} + e^{i\vq \cdot\tilde{\mathbf{A}}_2} + e^{i\vq \cdot (\tilde{\mathbf{A}}_1 + \tilde{\mathbf{A}}_2)}\,.
\end{equation}
With the same procedure discussed in the previous subsection, the linear spin wave excitations for the square lattice can be derived from Eq.~(\ref{eqn:bogoliubov-square}), and the result is shown in Fig.~\ref{fig:models}(d) in the main text.
The magnons disperse linearly with $q$ in the long wave length limit in this case.

\section{Numerical calculation}\label{appsec:ed-dmrg}

Linear spin wave theory is based on a mean-field approximation instead of an accurate fully quantum mechanical treatment.
To obtain more reliable information about the nQFI in the spontaneous symmetry breaking phases, we use density matrix renormalization group (DMRG) and exact diagonalization (ED) to study both the comb lattice and square lattice Heisenberg models.

Numerical results obtained by these two methods are complementary to each other.
DMRG simulation is a variational method that is well suited to obtain the (approximate) ground state wave function of quantum lattice models, especially in one dimension.
The quality of DMRG convergence can also be systematically estimated from bond dimension scaling and energy variance.
On the other hand, it is not straightforward to extract information about excited states from DMRG calculation.
ED can be used to analyze both the ground state and excited states with high precision, while being limited to very small system sizes due to the exponential growth of the Hilbert space dimension.

In this section, we will present DMRG and ED results of the comb lattice and square lattice models. 

\subsection{Comb lattice model}\label{appsec:comb-numerics}

The comb lattice is clearly bipartite, with sublattice $A$ and sublattices $(B,C)$ belonging to two different sets of sites.
MLM theorem tells us that, ground state manifold of antiferromagnetic Heisenberg models defined on bipartite lattices with finite volume is always in the angular quantum number sector with $S_{\rm tot} = \frac12|N_{\rm red} - N_{\rm blue}|$.
Since there are unequal amount of red and blue sites in the comb lattice, the ground state manifold is formed by a degenerate $SU(2)$ multiplet with $S_{\rm tot} = N_{\rm tot}/6 = L/2$ with degeneracy $2S_{\rm tot} + 1= L+1$.
We can ``select'' the ground state wave function which explicitly breaks the $SU(2)$ symmetry, by adding the training field term along some quantization axis.
For convenience, we choose $z$ direction as the ordering axis.
As described in the main text, the Hamiltonian we consider here is:
\begin{equation}
    \hat{H}(h) =  \hat{H}_{\rm comb} -h \sum_{j=1}^{L} \hat{O}_{j,z} = \hat{H}_{\rm comb} - h\sum_{j = 1}^L \left(-\hat{S}^z_{j,A} + \hat{S}^z_{j,B} + \hat{S}^z_{j,C}\right)\,.
\end{equation}

\begin{figure}[t]
    \centering
    \includegraphics[width=0.5\linewidth]{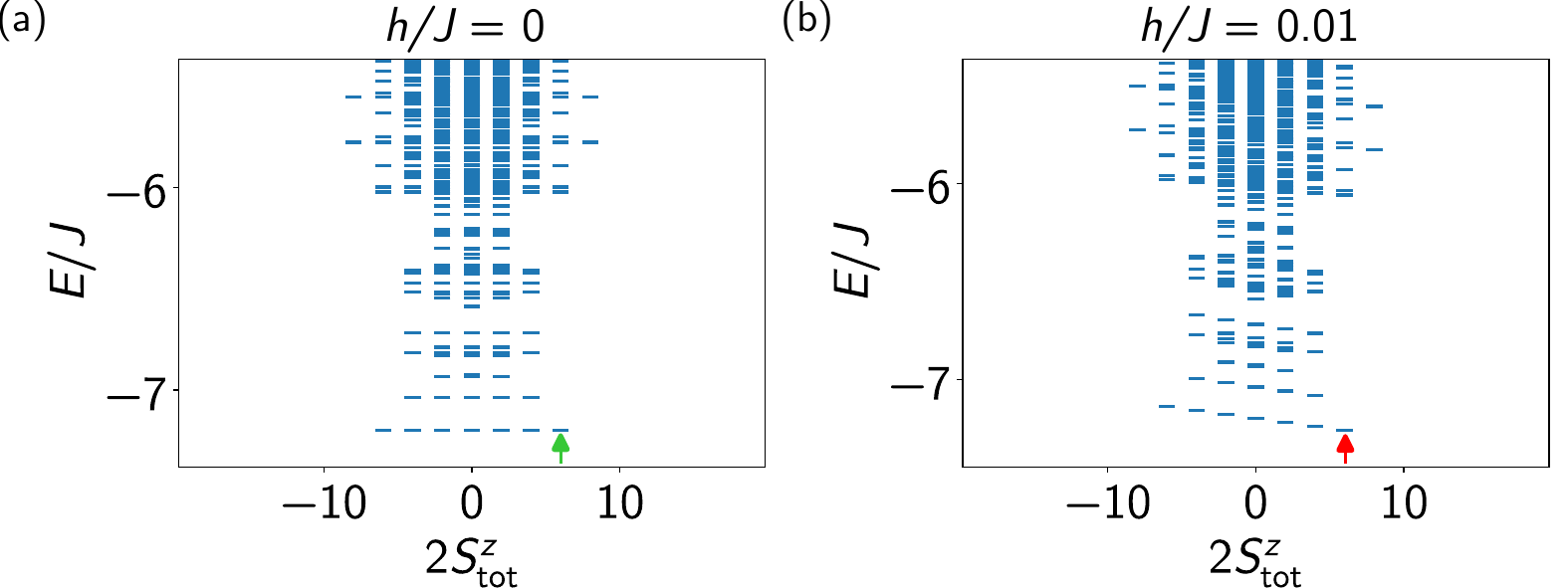}
    \caption{(a) The energy spectrum of the comb lattice model at $h = 0$ on $L=6$ lattice.
    The ground state manifold is formed by a $SU(2)$ multiplet with $S_{\rm tot} = 3$.
    (b) The energy spectrum of the comb lattice model at $h/J = 0.01$.
    Due to the presence of this training field, the degeneracy of the multiplet is lifted.
    The unique ground state in this case is the state with the largest magnetic quantum number $S_{\rm tot}^z$.
    }
    \label{fig:comb-training-field}
\end{figure}

We first use ED to study the basic structure of its eigenstates.
In the presence of this training field term, $S^{z}_{\rm tot}$ is a good quantum number that we can employ in the ED calculation.
According to MLM theorem, the ground state manifold is an $SU(2)$ multiplet with $S_{\rm tot} = L/2$.
Hence, we expect the state with SSB to appear in the good quantum number sector with $S^z_{\rm tot} = L/2$.
For a reference, we list the Hilbert space dimension of this  sector for various system sizes in Table \ref{tab:comb-dimension}.
The ED spectrum of this Hamiltonian with system size $L = 6$ are shown in Fig.~\ref{fig:comb-training-field}.
In Fig.~\ref{fig:comb-training-field}(a), the training field is turned off, and the ground state is clearly a seven-fold degenerate multiplet, as predicted by the MLM theorem.
In Fig.~\ref{fig:comb-training-field}(b), we turned on a small training field $h/J = 0.01$, and the degeneracy of the multiplet is instantly lifted, and the unique ground state [see the red arrow in Fig.~\ref{fig:comb-training-field}(b)] appears in the sector with $S^{z}_{\rm tot} = L/2 = 3$.

\begin{table}[t]
    \centering
    \begin{tabular}{c||c|c|c|c|c|c}
    \hline\hline
        $L$ & 3 & 4 & 5 & 6 & 7 & 8 \\
    \hline
        $N_{\rm tot}$ & 9 & 12 & 15 & 18 & 21 & 24 \\
    \hline
        ${\rm dim}(S_{\rm tot}^z = L/2)$ & 84 & 495 & 3,003 & 18,564 & 116,280 & 735,471 \\
    \hline\hline
    \end{tabular}
    \caption{Hilbert space dimension analysis for the antiferromagnetic Heisenberg model on the comb lattice.
    Here, $L$ stands for the number of unit cells, $N_{\rm tot} = 3L$ stands for the total number of spins, and ${\rm dim}(S_{\rm tot}^z = L/2)$ stands dimension of the symmetry sector in which the ground state with infinitesimal training field resides.
    }
    \label{tab:comb-dimension}
\end{table}

\begin{figure}[t]
    \centering
    \includegraphics[width=\linewidth]{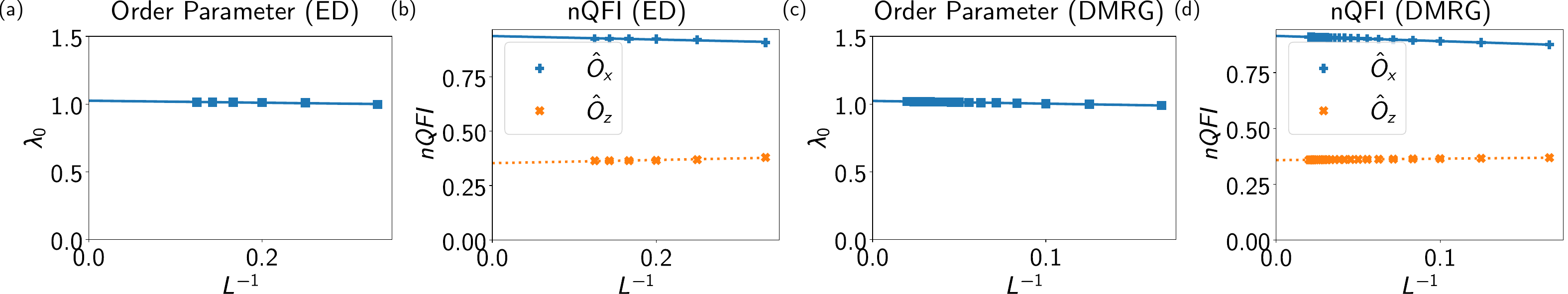}
    \caption{(a-b) The finite size scaling analysis of order parameter and nQFI of the comb lattice model. solved by ED.
    The ED calculations are performed with periodic boundary condition with a vanishing training field $h = 0$ for system sizes $L = 3, 4,\cdots ,8$.
    The SSB ground state is obtained from the symmetry sector with good quantum number $S^{z}_{\rm tot} = L/2$.
    (c-d) The finite size scaling analysis of order parameter and nQFI of the comb lattice model up to $L = 50$ unit cells, solved by DMRG.
    Here we perform the DMRG calculation with open boundary condition, and a finite training field $h/J = 0.01$.
    Panel (c) is identical to Fig.~\ref{fig:dmrg}(a) in the main text for ease of comparison.
    }
    \label{fig:comb-lattice-dmrg-ed}
\end{figure}

The above ED results tell us that the SSB ground state can be obtained in the $S^z_{\rm tot} = L/2$ sector even in the absence of a training field, corresponding to state labeled by the green arrow in Fig.~\ref{fig:comb-training-field}(a).
We then compute various observable quantities in this symmetry sector for different system sizes, including the nQFI of both $\hat{O}_{j,x}$ and $\hat{O}_{j,z}$ operators, and order parameter $\lambda_\mathbf{0} =\langle \Psi_G | \hat{O}_{j,z} |\Psi_G \rangle$ for system sizes $L = 3, 4, \cdots, 8$, which are shown in Figs.~\ref{fig:comb-lattice-dmrg-ed}(a-b).
One can notice that, nonvanishing value of $\lambda_\mathbf{0}$ can be extrapolated in the thermodynamic limit [see Fig.~\ref{fig:comb-lattice-dmrg-ed}(a)], indicating that this state is indeed an SSB state.
Similarly, the finite size scaling analysis nQFI of both $\hat{O}_{x}$ and $\hat{O}_z$ operators also saturate to finite values in the thermodynamic limit [see Fig.~\ref{fig:comb-lattice-dmrg-ed}(b)].

To access larger system sizes, we also perform DMRG calculations for the comb lattice model with open boundary condition.
Since DMRG is a variational method, we apply a small training field $h/J = 0.01$ to select the SSB state in the degenerate ground state manifold.
We solve the ground state wave function for system sizes $L = 6, 8, \cdots, 50$, and evaluated the order parameter and nQFI values.
During optimization, the maximum bond dimension of the matrix product state saturates at $\chi = 21$ even for the largest system size we studied, indicating good convergence. 
The order parameter and nQFI solved from DMRG are shown in Figs.~\ref{fig:comb-lattice-dmrg-ed}(c-d).
Comparing the results from ED and DMRG, the order parameter and nQFI extrapolated to the thermodynamic limit show great agreement.

\subsection{Square lattice model}\label{appsec:sq-numerics}

In this subsection, we discuss the ED and DMRG results of the square lattice model.
Since the square lattice is bipartite with equal amount of sites in the two partitions, the MLM theorem will apply, and the ground state manifold has angular quantum number $S_{\rm tot} = \frac12|N_{\rm red} - N_{\rm blue}| = 0$, meaning that it is a nondegenerate singlet state.
Similar to the discussion in the previous subsection, to trigger a spontaneous symmetry breaking state for finite size systems, we consider Hamiltonian with following form:
\begin{equation}\label{eqn:training-field-square-lattice}
    \hat{H}(h) =\hat{H}_{\rm square} - h \sum_{\tilde{\vcr}} \hat{O}_{\tilde{\vcr}, z} = \hat{H}_{\rm square} - h \sum_{\tilde{\vcr}} \left( -\hat{S}^z_{\tilde{\vcr}, A} + \hat{S}^z_{\tilde{\vcr}, B}\right)\,,
\end{equation}
where $h$ is the training field.

\begin{figure}[t]
    \centering
    \includegraphics[width=\linewidth]{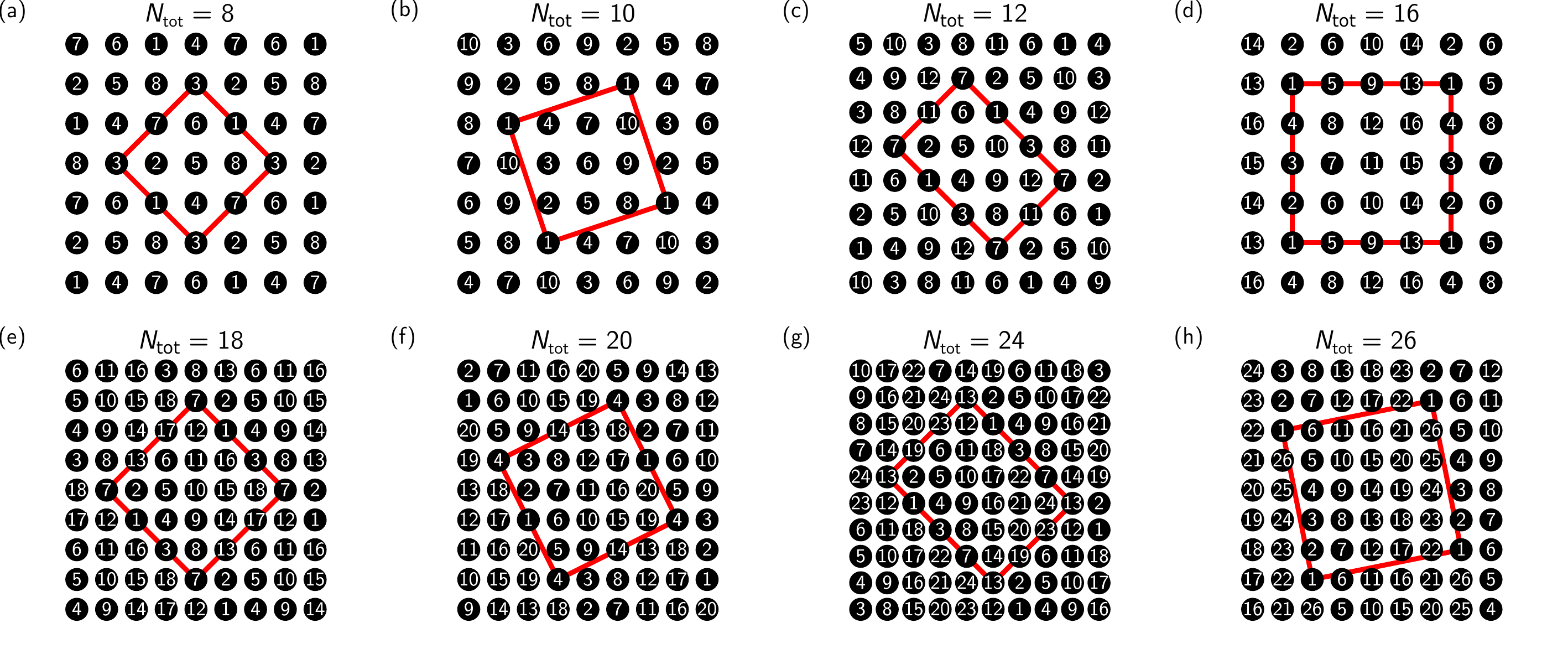}
    \caption{(a-h) The (tilted) periodic boundary conditions that we use for the ED calculation of the square lattice antiferromagnetic Heisenberg model.
    Here, the black circles represent the lattice sites, and the circles labeled by the same number represent the equivalent sites according to the chosen periodic boundary conditions.
    The red quadrilaterals represent the ``edges'' of the chosen periodic boundary conditions.
    }
    \label{fig:boundary-conditions}
\end{figure}

\begin{table}[t]
    \centering
    \begin{tabular}{c || c|c|c|c|c|c|c|c }
    \hline\hline
        $N_{C}$ & 4 & 5 & 6 & 8 & 9 & 10 & 12 & 13 \\
    \hline
        $N_{\rm tot}$ & 8 & 10 & 12 & 16 & 18 & 20 & 24 & 26 \\
    \hline
        ${\rm dim}(S_{\rm tot}^z = 0)$ & 70 & 252 & 924 & 12,870 & 48,620 & 184,756 & 2,704,156 & 10,400,600 \\
    \hline\hline
    \end{tabular}
    \caption{Hilbert space dimension analysis for the antiferromagnetic Heisenberg model on the square lattice.
    Here $N_C$ stands for the number of unit cells involved in the calculation, $N_{\rm tot}$ stands for the total number of spins, and ${\rm dim}(S_{\rm tot}^z = 0)$ is the dimension of the symmetry sector that we considered in the calculation.
    }
    \label{tab:square-dimension}
\end{table}

\begin{figure}[t]
    \centering
    \includegraphics[width=0.75\linewidth]{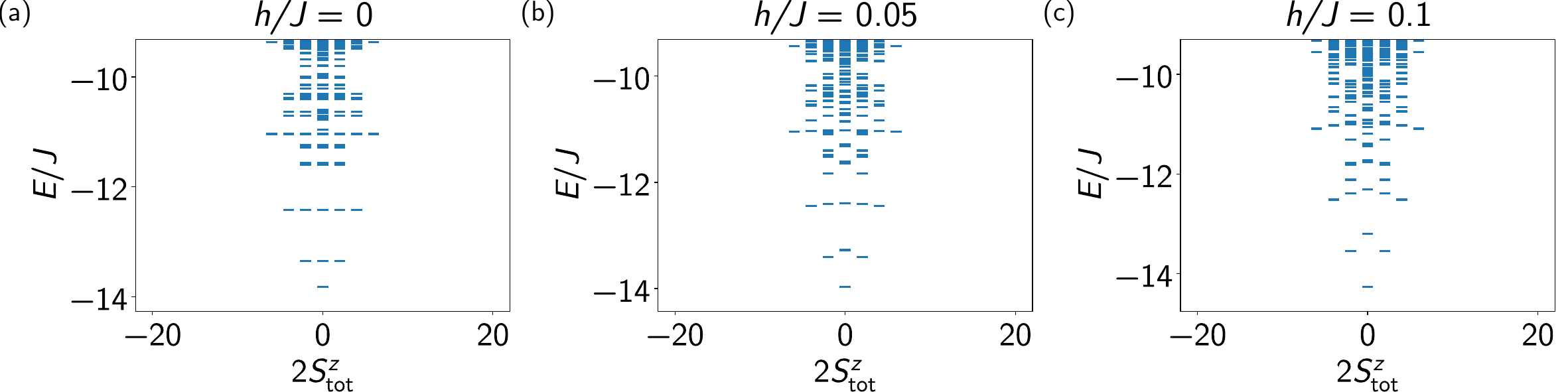}
    \caption{The full spectrum of the Hamiltonian Eq.~(\ref{eqn:training-field-square-lattice}) with different values of $h$.
    Here the system size is $N_{\rm tot} = 20$.
    The ground state is nondegenerate in all three panels.
    }
    \label{fig:square-lattice-training-field-energy}
\end{figure}

\begin{figure}[t]
    \centering
    \includegraphics[width=0.5\linewidth]{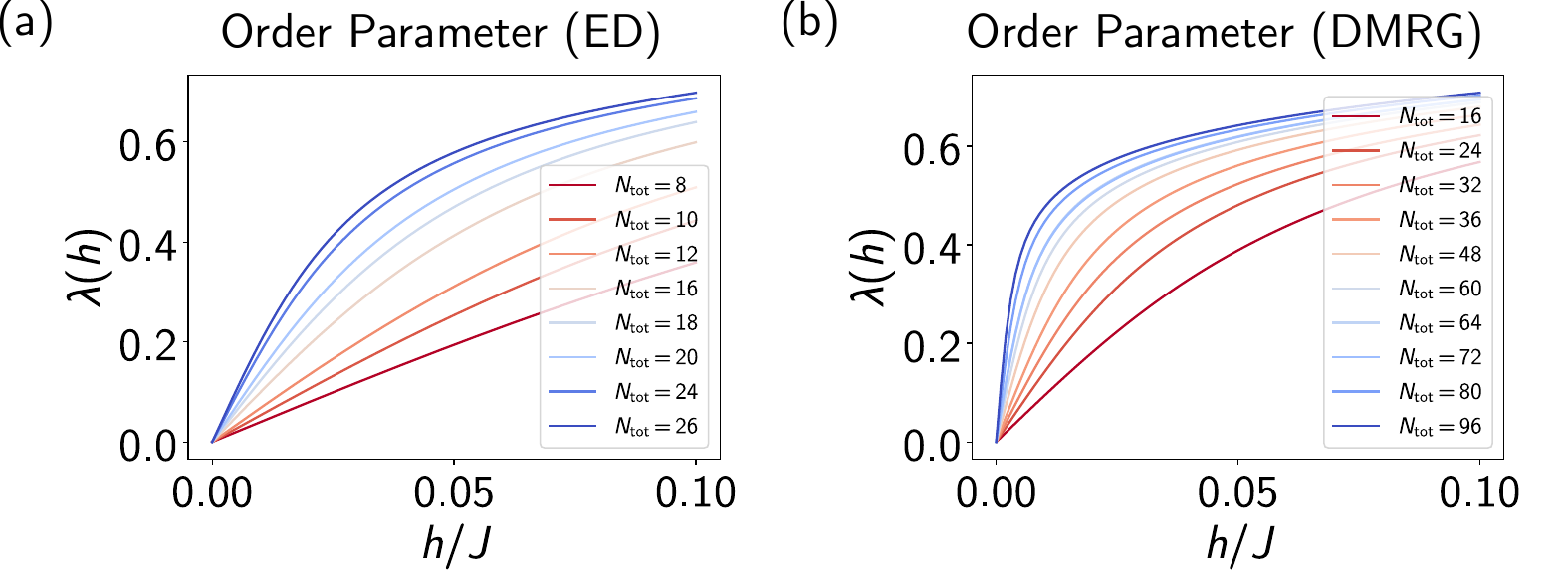}
    \caption{
    The order parameter as functions of training field $h$ and system size solved by ED (a) and DMRG (b).
    Here we use periodic boundary conditions in ED calculation, and open boundary conditions in DMRG calculation.
    }
    \label{fig:square-op}
\end{figure}

We first discuss the energy spectrum structure.
For reference, in Fig.~\ref{fig:boundary-conditions}, we show the shapes and sizes of the periodic clusters we use in ED calculation.
Tilted square lattices with $N_\text{tot} = 8,10,12,16,18,20,24$ and $26$ spins are considered. 
We have also listed the dimensions of the $S^z_\text{tot} = 0$ symmetry sectors on these lattices in Table \ref{tab:square-dimension}, where the nondegenerate singlet ground state resides.
In Fig.~\ref{fig:square-lattice-training-field-energy}, we show the low energy spectrum of the Hamiltonian for different values of hon a lattice with $N_{\rm tot} = 20$ sites solved by ED. 
The ground state stays in the symmetry sector with $S^z_{\rm tot} = 0$ and remains nondegenerate. 
Therefore, we expect the order parameter $\lambda(h) \equiv \langle \hat{O}_z\rangle$ will be a smooth function of the training field $h$.

We then evaluated the value of the order parameter with training field strength $0 \leq h/J \leq 0.1$ on lattices with different sizes, and the results are shown in Fig.~\ref{fig:square-op}(a).
Indeed, the order parameter is zero at $h = 0$ and continuously increases to nonzero values when $h$ is gradually turned on.
When the system size gets larger, the function $\lambda(h)$ also becomes more ``kinky''.
To access larger system sizes, we also use DMRG to solve the ground state and evaluate the nQFI.
Using open boundary conditions and maximum bond dimension $\chi = 1200$, we solve the Hamiltonian on ten different lattice sizes with different aspect ratios: $N_{\rm tot} = 4\times 4 = 16, N_{\rm tot} = 6\times 4 =24, N_{\rm tot} = 8\times 4 = 32, N_{\rm tot} = 6\times 6 = 36, N_{\rm tot} = 8\times 6 = 48, N_{\rm tot} = 12 \times 6 = 72, N_{\rm tot} = 8\times 8 = 64, N_{\rm tot} = 10\times 8 = 80$ and $N_{\rm tot} = 12\times 8 = 96$.
Order parameters obtained from these DMRG calculations are shown in Fig.~\ref{fig:square-op}(b).
Similar tendency to the ED results can be seen, and due to the larger system sizes involved in the DMRG calculation, the ``kinky'' signature is more prominent in the DMRG results.
We expect that a true spontaneous symmetry breaking ground state can only be achieved by taking the thermodynamic limit {\it before} the zero training field limit \cite{Kaplan1989Order} :
\begin{equation}
    \lim_{h \to 0} \lim_{N_{\rm tot} \to \infty} \lambda(h) \neq 0\,.
\end{equation}
Obviously, the order of these two limits cannot be exchanged.

\begin{figure}[t]
    \centering
    \includegraphics[width=\linewidth]{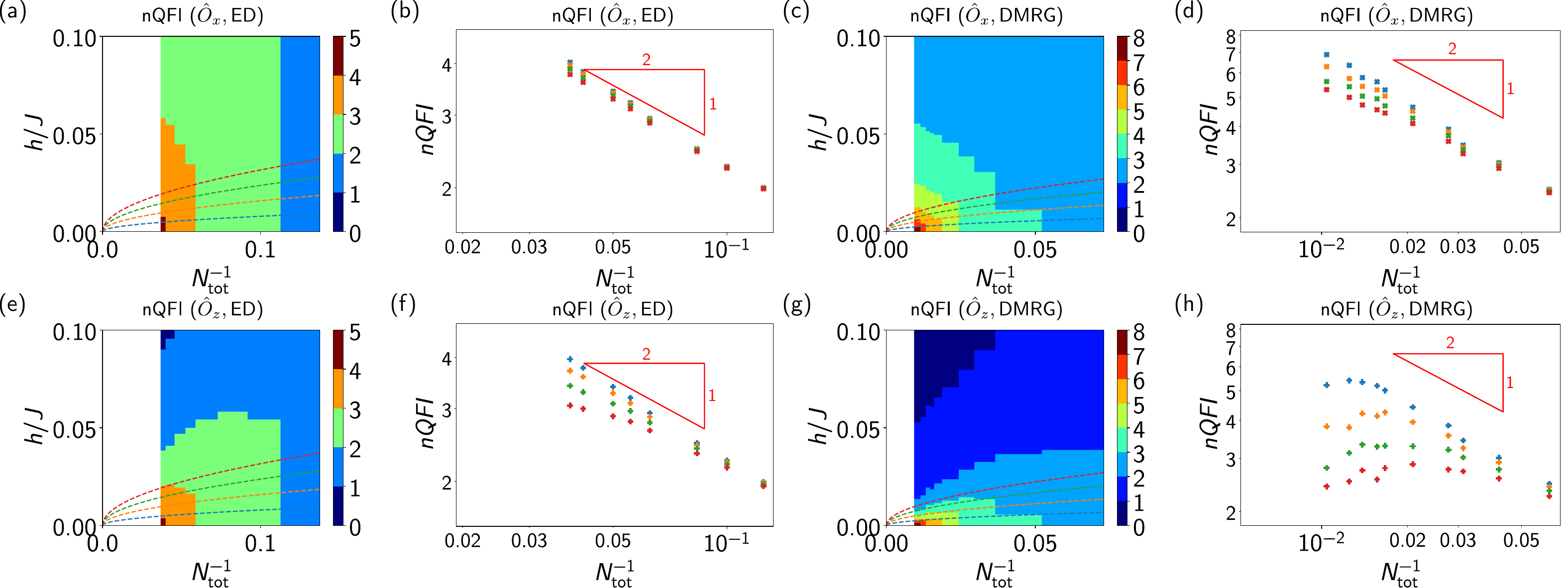}
    \caption{(a) The nQFI of $\hat{O}_x$ operator as a function of training field $h$ and system size solved from ED calculation.
    (b) Finite size scaling analysis of nQFI of $\hat{O}_x$ operator for the square lattice model, along the dashed lines in panel (a).
    (c-d) DMRG calculation results corresponding to panels (a-b), where we use open boundary conditions and the maximum bond dimension is $\chi = 1200$.
    (e-h) Same as (a-d) but for the $\hat{O}_z$ operator.
    Both axis in panels (b,d,f,g) are logarithmically scaled, and the red triangles serve guides to the eyes, indicating $\propto \sqrt{N_{\rm tot}}$ scaling.
    }
    \label{fig:square-lattice-finite-size}
\end{figure}

Our next step is to perform finite size scaling analysis for the nQFI obtained from both ED and DMRG calculations.
Since the thermodynamic limit cannot be directly reached in numerical calculations, we evaluate the nQFI for different system sizes with varying training fields and extrapolate to the thermodynamic limit.
In Fig.~\ref{fig:square-lattice-finite-size}(a), we show the nQFI of $\hat{O}_x$ operator as a function of both $h$ and the system size $N_{\rm tot}$ from ED calculation.
One could notice that the nQFI increases both as $N_{\rm tot} \to \infty$ and $h \to 0$.
To find out the system size ``scaling law'' of the SSB state, we study how the nQFI changes with the system size while tuning the training field according to:
\begin{equation}
    h/J = \frac{\alpha}{\sqrt{N_{\rm tot}}}\,,
\end{equation}
where $\alpha = 0.025, 0.05, 0.075$ and $0.1$.
These trajectories are labeled by blue, orange, green and red dashed lines in Fig.~\ref{fig:square-lattice-finite-size}(a), respectively.
The nQFI as functions of the system size are shown in Fig.~\ref{fig:square-lattice-finite-size}(b) using logarithmic scale.
Comparing the data points with the red triangle, we indicates that the nQFI of $\hat{O}_x$ grows with system size slightly faster than $\propto \sqrt{N_{\rm tot}}$ along these trajectories.
We also perform the same finite size scaling analysis for the DMRG data, and the results can be seen in Figs.~\ref{fig:square-lattice-finite-size}(c-d).
Similar finite size scaling behavior can be observed, although the growth of nQFI with system size becomes ``slower'' with a larger training field [see the data along the red dashed curve in Fig.~\ref{fig:square-lattice-finite-size}(d)].

The behavior of the nQFI of $\hat{O}_z$ is very different.
In Figs.~\ref{fig:square-lattice-finite-size}(e, g), we show the nQFI of $\hat{O}_z$ as functions of $h$ and $N_{\rm tot}$ from ED and DMRG, respectively.
We notice that, the nQFI of $\hat{O}_z$ actually decreases when the system size gets larger with a nonzero training field, in contrast to the behavior of $\hat{O}_x$.
This trend is also reflected in Fig.~\ref{fig:square-lattice-finite-size}(h), where the nQFI along all the dashed trajectories bends downward at large system sizes.

\begin{figure}[t]
    \centering
    \includegraphics[width=0.75\linewidth]{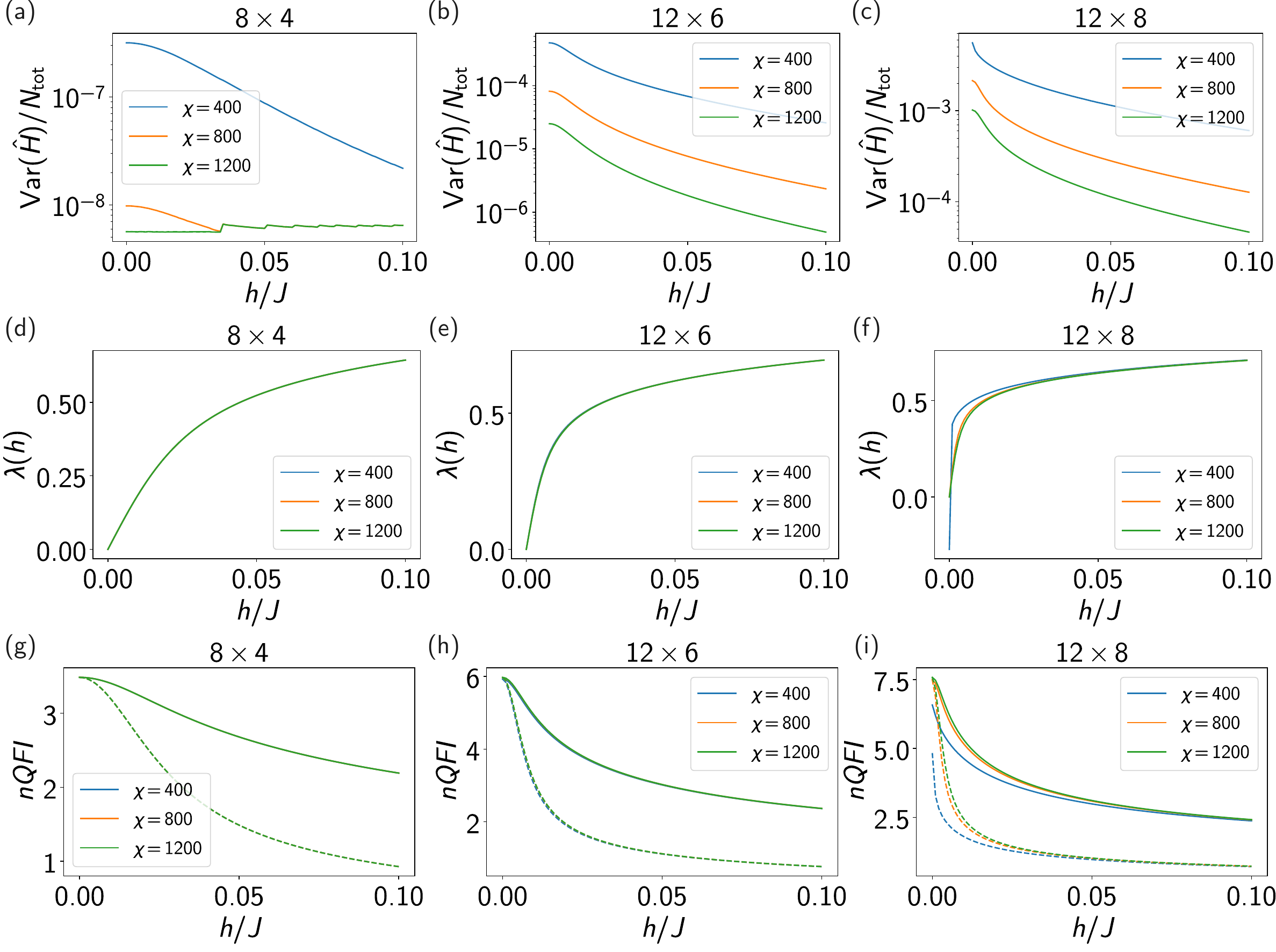}
    \caption{
    Bond dimension scaling analysis for square lattice model.
    Here we consider three bond dimension values $\chi = 400, 800$ and $1200$, which are respectively represented by blue, orange and green curves in all panels.
    (a-c) Hamiltonian variances, (d-f) order parameter, and (g-i) nQFI of $\hat{O}_x$ (solid lines) and $\hat{O}_z$ (dashed lines) operators for system sizes $N_{\rm tot} = 8 \times 4, N_{\rm tot} = 12 \times 6$ and $ N_{\rm tot} = 12 \times 8$.
    }
    \label{fig:bond-dim-scaling}
\end{figure}

Finally, we address the issue about the accuracy of DMRG calculations. 
As mentioned, the DMRG results shown in Fig.~\ref{fig:square-op}(b), Figs.~\ref{fig:square-lattice-finite-size}(c-d) and (g-h) have maximum bond dimension $\chi = 1200$.
These results might be not accurate due to the limitation of maximum bond dimension, especially when the ``width'' of the system gets larger.
To quantify the accuracy of the calculation, we introduce the following Hamiltonian variance:
\begin{equation}\label{eqn:hamiltonian-variance}
    {\rm Var}(\hat{H}) = \langle \Psi | \hat{H}^2 |\Psi\rangle - |\langle \Psi | \hat{H} | \Psi\rangle |^2\,,
\end{equation}
where $\Psi$ is the matrix product state solution from the DMRG program.
Obviously, this quantity will vanish if the DMRG solution is an exact eigenstate of the Hamiltonian, and its deviation from zero measures the accuracy of the numerical result.
Figs.~\ref{fig:bond-dim-scaling}(a-c) show the Hamiltonian variance of bond dimensions $\chi = 400, 800$ and $1200$ for three different system sizes $N_{\rm tot} = 8\times 4$, $N_{\rm tot} = 12\times 6$ and $N_{\rm tot} = 12\times 8$.
As one would expect, the accuracy of DMRG calculations reduce with the width of the lattice. 
On the largest system we studied, the Hamiltonian variance per site reaches $10^{-4} \sim 10^{-3}$ at a bond dimension $\chi = 1200$.

We also analyze the order parameter evaluated from the solutions with different maximum bond dimensions in Figs.~\ref{fig:bond-dim-scaling}(d-f).
When the width of the system is either $4$ or $6$ sites, the order parameter from the solutions with a smaller $\chi$ is slight larger than that obtained from a larger $\chi$, but the difference is very small.
However, as we see in Fig.~\ref{fig:square-lattice-finite-size}(f), the order parameter from $\chi = 400$ at zero training field is far from zero, meaning that it {\it fails} to converge to a singlet state when the system width is increased to $8$.
Nonetheless, the results obtained with $\chi = 800$ and $1200$ are reasonable and show excellent agreement.
Similarly, we also study the bond dimension dependency of nQFI, and the results are shown in Figs.~\ref{fig:bond-dim-scaling}(g-i).
Once again, when the system width is either $4$ or $6$, the nQFI for both $\hat{O}_x$ (solid lines) and $\hat{O}_z$ (dashed lines) obtained across these bond dimensions is nearly identical, with smaller $\chi$ only slightly underestimating the nQFI.
For a width of $8$, the $\chi = 400$ calculation shows noticeable truncation effects, and the results from $\chi = 1200$ calculation are slightly greater than those from $\chi = 800$ calculation.
Therefore, based on the systematic trend with bond dimension, we expect the exact nQFI values for widths $4$ and $6$ to be well approximated by the $\chi = 1200$ results, whereas for a width of $8$, the exact nQFI is likely slightly larger than the $\chi = 1200$ value.

\section{Kondo cluster problem}\label{appsec:4site-kondo}

We study a four-site model on the vertices of a square, and consider one local moment, one spinful conduction electron with spin degrees of freedom. 
The Hamiltonian of the four-site model is:
\begin{align}
    \hat{H} &= \hat{H}_f + \hat{H}_c + J_{\mathrm{K}} \sum_{i} \hat{\mathbf{S}}_i \cdot \sum_{\alpha\beta}\hat{c}^\dagger_{i\alpha} \frac{\bm{\sigma}_{\alpha\beta}}{2} \hat{c}_{i\beta} \,, \\ 
    \hat{H}_f &= J\sum_{\langle i,j\rangle} \hat{\mathbf{S}}_i \cdot  \hat{\mathbf{S}}_j \,, \\ 
    \hat{H}_c &= t\sum_{\langle i,j\rangle} \sum_{\alpha} \hat{c}^\dagger_{i\alpha} \hat{c}_{j\alpha} + h.c. \,,
\end{align}
where $i=1,\dots,4$ labels sites and $\alpha,\beta=\uparrow,\downarrow$ label spin degrees. 
Here $J_{\mathrm{K}}$ is Kondo coupling strength, $J$ is Heisenberg coupling strength, $t$ is hopping amplitude and $\langle i,j\rangle$ means nearest sites. 
By tuning $J_{\mathrm{K}}$, there is a crossover from AFM-like ground state at small $J_{\mathrm{K}}$ to Kondo singlet ground state at large $J_{\mathrm{K}}$. 

This model can be viewed as having three qubits per site. In this subsection, we define quantum information quantities to capture the entanglement of these qubits. 
We define QFI with staggered operator $\hat{O}_{\rm tot}= \sum_{i} (-1)^{i} [\hat S^z_i - (\hat n_{i\uparrow} - \hat n_{i\downarrow})]$ for the full system as $f_Q^{\rm tot}$. 
We further denote nQFI of the subsystem that contains only four local moments and only four conduction electrons with $\hat{O}_f= \sum_{i} (-1)^{i} \hat S^z_i$ and $\hat{O}_c= \sum_{i} (-1)^{i} (\hat n_{i\uparrow} - \hat n_{i\downarrow})$ as $f_Q^{f}$ and $f_Q^{c}$, respectively.

In the $J_{\mathrm{K}}\to \infty$ limit, there is a unique Kondo singlet ground state: 
\begin{equation}
    |\Psi_g\rangle = \bigotimes_i \frac{1}{\sqrt{2}} \Big{(} |\uparrow01\rangle_i - |\downarrow10\rangle_i \Big{)} \,,
\end{equation}
where the first qubit stands for spin, the second and third qubits stand for occupation number of up and down spin conduction electron. 
The reduced density matrix $\rho_{f}=\frac{1}{16} \mathbf{1}_{16}$.
It is straightforward to show that $f_Q^{\text{tot}}=3$ and $f_Q^{f}=0$ for this state.

In the $J_{\mathrm{K}}\to 0^+$ limit, there is also a unique ground state. 
We can understand this state by treating Kondo coupling term as a perturbation $\hat{H}_1$ and treating $\hat{H}_0=\hat{H}_f+\hat{H}_c$ as unperturbed Hamiltonian.

The local moment Hamiltonian can be written as:
\begin{equation}
    \hat{H}_f = \frac{J}{2} \left(\hat{\mathbf{S}}^2-\hat{\mathbf{S}}_A^2-\hat{\mathbf{S}}_B^2 \right) \,,
\end{equation}
where $\hat{\mathbf{S}}=\sum_i\hat{\mathbf{S}}_i$, $\hat{\mathbf{S}}_A=\hat{\mathbf{S}}_1 + \hat{\mathbf{S}}_3$ and $\hat{\mathbf{S}}_B=\hat{\mathbf{S}}_2 + \hat{\mathbf{S}}_4$.
There are good quantum number $S_A$, $S_B$, $S$ and $M$. The eigenstates and their energies can be summarized Table~\ref{tab:Hf_states}.
\begin{table}[t]
    \centering
    \begin{tabular}{ccc|c|c}
    \hline\hline
         $S_A$ &$S_B$ &$S$ &$E/J$ &degeneracy  \\
         \hline
         1 &1 &0 &$-2$ &$1$ \\ 
         1 &1 &1 &$-1$ &$3$ \\ 
         1 &0 &1 &$0$ &$3$ \\
         0 &1 &1 &$0$ &$3$ \\
         0 &0 &0 &$0$ &$1$ \\
         1 &1 &2 &$1$ &$5$ \\
    \hline\hline
    \end{tabular}
    \caption{Eigenvalues of $\hat{H}_f$ in different symmetry sectors.}
    \label{tab:Hf_states}
\end{table}
The explicit ground state is the resonant valence bond (RVB) state $\psi^f_g=\frac{1}{\sqrt{3}}(|(12)(34)\rangle - |(14)(23)\rangle )$ where each parenthesis indicates a singlet pair $|(1,2)\rangle = \frac{1}{\sqrt{2}}\left(|\uparrow_1\downarrow_2\rangle-|\downarrow_1\uparrow_2\rangle\right)$. 
This state $\psi^f_g$ has $f_Q^{f}=8/3$.

The conduction electron Hamiltonian in momentum space is:
\begin{equation}
    \hat{H}_c = 2t \sum_{k,\alpha} \cos k \, \hat{c}_{k\alpha}^\dagger \hat{c}_{k\alpha}\,.
\end{equation}
We consider the case of half filling $N_c=4$. The ground state of $H_c$ has four-fold degeneracy:
\begin{equation}
    \begin{aligned}
    |\psi_1\rangle &= \hat{c}^\dagger_{0\uparrow}\hat{c}^\dagger_{0\downarrow} \hat{c}^\dagger_{\frac{\pi}{2}\uparrow}\hat{c}^\dagger_{\frac{\pi}{2}\downarrow} |0\rangle \,, \\
    |\psi_2\rangle &= \hat{c}^\dagger_{0\uparrow}\hat{c}^\dagger_{0\downarrow} \hat{c}^\dagger_{-\frac{\pi}{2}\uparrow}\hat{c}^\dagger_{-\frac{\pi}{2}\downarrow} |0\rangle \,, \\
    |\psi_3\rangle &= \hat{c}^\dagger_{0\uparrow}\hat{c}^\dagger_{0\downarrow} \hat{c}^\dagger_{\frac{\pi}{2}\uparrow}\hat{c}^\dagger_{-\frac{\pi}{2}\downarrow} |0\rangle \,, \\
    |\psi_4\rangle &= \hat{c}^\dagger_{0\uparrow}\hat{c}^\dagger_{0\downarrow} \hat{c}^\dagger_{-\frac{\pi}{2}\uparrow}\hat{c}^\dagger_{\frac{\pi}{2}\downarrow} |0\rangle \,.
    \end{aligned} 
\end{equation}
The perturbation term $H_1$ gives rise to a second order effective term for $H_c$ via:
\begin{align}\label{eqn:Heff}
    \hat{H}_{\rm eff} = \hat{H}_c +  \sum_{n\neq g} \langle \Psi_g| \hat{H}_1|n\rangle \frac{1}{E_g-E_n} \langle n| \hat{H}_1|\Psi_g\rangle \,.
\end{align}
where $|n\rangle$ runs over all exited states of $\hat{H}_f$. 
Using symmetry analysis, we can show $H_{\rm eff}$ in the four-fold degenerate space takes the form:
\begin{equation}
    \hat{H}_{\rm eff} = \hat{H}_c + \begin{psmallmatrix}
        A&B&0&0\\
        B&A&0&0\\
        0&0&C&D\\
        0&0&D&C
    \end{psmallmatrix}\,,
\end{equation}
where $A$, $B$, $C$, $D$ can be determined from Eq.~(\ref{eqn:Heff}). 
Therefore, the perturbed ground state will be a singlet. 
Further calculations show that the perturbed ground state is:
\begin{align}
    |\psi^c_g\rangle = \frac{1}{\sqrt{2}} \hat{c}^\dagger_{0\uparrow}\hat{c}^\dagger_{0\downarrow} 
    \left(\hat{c}^\dagger_{\frac{\pi}{2}\uparrow}\hat{c}^\dagger_{\frac{\pi}{2}\downarrow} -\hat{c}^\dagger_{-\frac{\pi}{2}\uparrow}\hat{c}^\dagger_{-\frac{\pi}{2}\downarrow} \right)|0\rangle\,.
\end{align}
Noticing that nQFI of conduction electron part can be written as $f_Q^c= \langle \psi^c_g| \left(\sum_k\hat{c}^\dagger_{k+\pi,\uparrow} \hat{c}_{k,\uparrow} - \hat{c}^\dagger_{k+\pi,\downarrow} \hat{c}_{k,\downarrow}\right)^2 |\psi^c_g\rangle$.
The nQFI of the ground state $|\Psi_g\rangle=|\psi^f_g\rangle\otimes |\psi^c_g\rangle$ is:
\begin{align}
    f_Q^{\text{tot}} &= \frac13 \left(f_Q^f + f_Q^c\right) = \frac13\left(\frac83+6\right) = \frac{26}{9}\,.
\end{align}

\end{document}